# Scale-Resolved Diagnostics Reveal the Operational Boundaries of Plant Genomic Language Models

**Dasol Kim, Yoon Kyung Lee, Hee-Jong Koh and Tae In Ahn[*]**

Department of Agriculture, Forestry and Bioresources, College of Agriculture and Life Sciences, Seoul National University, Seoul 08826, Republic of Korea

*Correspondence: Tae In Ahn (tiahn@snu.ac.kr)

# Abstract

Genomic language models (gLMs) capture conservation and sequence grammar and are proposed for crop breeding, but whether their scores reach molecular consequences or complex traits is largely untested in breeding-scale panels. We evaluated three plant gLMs (GPN, PlantCaduceus, AgroNT; PlantCAD2 and a grass-trained GPN in some tests) at three scales—sequence, molecular consequence and trait association—in rice (222 accessions, 5 traits), Arabidopsis (1001 Genomes, 6 traits) and maize (229–236 lines, 3 traits). Probes on frozen encoders read codon position (accuracy 85–97%). Scores separated stop-gain from synonymous variants (AUC 0.70–0.82) but barely missense or splice-site variants (0.48–0.59), and consequence-class probes underperformed a codon-only baseline. Most-constrained non-coding variants were depleted in open chromatin in 19 of 21 model–tissue comparisons, whereas alignment conservation was enriched in all five contexts tested (significantly in three). Only among maize SNPs alignable across angiosperms were model scores also enriched. Gene-level scores were nearly uncorrelated with GWAS statistics ($|\rho| \leq 0.08$), constrained rice variants were not enriched among trait-associated ones (0.8- to 1.1-fold), GPN's top SNP at association loci was the lead no more often than chance, and embeddings rarely exceeded both genomic best linear unbiased prediction and control projections of the genotypes. A GPN trained within the target clade had higher coding-constraint enrichment in all three species and slightly higher trait association in two. Variants scored as most damaging were concentrated among rare variants (odds ratio 1.4–5.7), which our association scans excluded. In these panels, gLMs read sequence grammar and flagged stop-gain variants but not common trait-associated ones.

# Significance Statement

Language models trained on DNA are being proposed as tools for prioritizing genetic variants in crop breeding. We asked what such models can already tell us, using public models and breeding-scale panels of rice, Arabidopsis and maize. The models recognized where genes and codons lie and flagged stop-gain variants, which cut proteins short. Their scores largely did not locate regulatory DNA and were nearly unrelated to the traits measured in the panels. One reason is that the variants the models rank as most damaging are rare, whereas association studies in such panels test common variants, yet even among common variants the scores missed trait-associated ones. The results show where sequence-only models are informative today, and where they are not yet.

# Introduction

Genomic language models (gLMs), neural networks pre-trained on DNA by masked or autoregressive language modeling (1–12), score any variant without labels or fine-tuning, from the change in likelihood between its alleles. For plant genomes this approach was introduced with GPN, and three architecturally distinct plant gLMs, GPN, PlantCaduceus and AgroNT, have appeared since 2023, with newer models following (13–20). AgroNT was proposed as a tool for prioritizing functional variants (15), and downstream use has moved toward the phenotype: gLM-based genomic prediction has been proposed for breeding (21), embeddings from DNA language models have been reported to improve on SNP-based prediction for several traits in soybean, rice and maize (22, 23), and GPN scores combined with linkage disequilibrium (LD) have been reported to enrich genome-wide association study (GWAS) hits and proposed for fine-mapping and polygenic risk scores (13).

What these scores measure is clearer than how far they reach. A zero-shot likelihood, learned across genomes, tracks functional constraint rather than molecular activity (1) and is itself only a proxy for fitness (24). Variants that constraint scores flagged as deleterious included known phenotype-altering variants more often than expected (25), and constraint or functional annotation used to weight markers has improved genomic prediction for some traits (26–28); the sequence models reviewed for plant breeding, however, relate to intermediate properties such as expression or conservation rather than to breeding goals (29). Purifying selection keeps strongly deleterious variants rare (30–33), whereas association studies have little power for rare variants (34). In human genomes, frozen gLM embeddings separated pathogenic from common variants but underperformed track-trained models on molecular quantitative trait loci (QTLs) (35) and did not consistently improve on supervised models trained on one-hot-encoded sequence in regulatory genomics (36–38). On bacterial promoters, gLM scores followed sequence composition rather than regulatory logic (39). In plants, the studies that introduced GPN, PlantCaduceus and AgroNT took allele frequency or conservation as evidence of constraint, described consequence classes without measuring their separation, tested trait association only as enrichment of Arabidopsis GWAS hits, and checked known causal variants of large effect. To our knowledge, no study in plants has followed one zero-shot score from sequence to phenotype under a single protocol, and a recent review concluded that the practical value of these models in breeding has yet to be rigorously validated (29).

Here we tested how far a single zero-shot score carries across three levels that are causally linked but measured differently, sequence grammar (where a variant sits), molecular consequence (what the change does) and phenotype association, asking at each level whether the score outperforms a matched baseline. Because newer models add parameters, context and training genomes (10, 16, 40), we also asked whether improving a model at the sequence level carries over to the other levels, by matching the training clade to the target species. We applied one protocol, which we call the Plant gLM Evaluation Framework, to three plant gLMs, GPN, PlantCaduceus and AgroNT (the core models below), in rice, *Arabidopsis thaliana* and maize, panels that differ in whether they fall inside the models’ training clades and in how well genotype alone predicts their traits (Fig. 1; Table S1). We evaluated zero-shot scores and supervised probes on frozen representations, the uses the model papers propose for variant prioritization and the ones feasible in plant breeding, where a trait is typically phenotyped in a few hundred accessions; fine-tuning was outside our scope.

The scores reached sequence grammar and the most severe coding consequences but not regulatory sequence or trait association, and, as expected of deleterious variation (30–33, 41, 42), the variants they ranked as most damaging were concentrated among rare variants, which our association scans excluded.

# Results

## Scale 1: the models encode sequence grammar

Consistent with what the model papers reported for gene structure (13–15), probes on frozen hidden states showed that all three models encode genomic region and codon position in our panels (Fig. 2a,b; Fig. S1). On 10,000 rice SNPs (2,500 in each region), layer-wise linear probes separated coding, untranslated (UTR), intronic and intergenic positions with a peak accuracy of 0.58 (GPN), 0.54 (PlantCaduceus) and 0.57 (AgroNT), against 0.25 for chance (balanced classes) and 0.33 for a one-hot encoding of the five bases around the SNP; on the coding SNPs (about 2,500), codon-position accuracy reached 0.855, 0.876 and 0.865, against 0.494 for the one-hot encoding and 0.477 for the majority class. In all three species, trained encoders exceeded randomly initialized copies of the same architectures, the k-mer composition of the input window and all 100 label permutations, and the peaks held under blocked and chromosome hold-outs (Fig. S1). Across the three species, region and codon-position accuracies were 0.54–0.80 and 0.85–0.97 (0.94–0.97 in *Arabidopsis* and maize), including for the Brassicales-trained GPN in rice and maize (Fig. 2a,b).

The most-constrained SNPs of GPN and PlantCaduceus were enriched in coding sequence. Among rice gene-body SNPs, 69% of GPN’s and 62% of PlantCaduceus’s most-constrained 1% were coding, against 29% of all gene-body SNPs (2.4- and 2.1-fold; Fig. 2c), and the enrichment held in *Arabidopsis* (90–96% against 47%) and maize (38–50% against 18%), where all three models were compared on the same sample of about 100,000 gene-body SNPs. AgroNT’s most-constrained 1% was coding for 12% of SNPs in rice and 2% in maize, below the gene-body share, and for 56% in *Arabidopsis* (1.2-fold; Fig. 2c).

## Scale 2: the scores separate only the most severe consequences

Scale 1 asks where a variant sits; Scale 2 asks what the change does. Of the tests below, only the AUC analysis measures consequence directly; the consequence probe and open chromatin also depend on where a variant sits. Annotated consequence classes were separated only where the disruption was most severe. Every model in every species scored stop-gain variants as more damaging than synonymous ones (area under the ROC curve, AUC, 0.70–0.82; 1-Mb block bootstrap). Missense variants were separated weakly, and only in *Arabidopsis* (AUC 0.52–0.59); in rice and maize AUCs were 0.48–0.51, and the largest of the four significant deviations from 0.5 was 0.024 (Fig. 3a). On the coding variants that also had a conservation score, alignment conservation separated missense better than the models (0.54–0.65 against 0.47–0.59) and stop-gain worse (0.59–0.66 against 0.72–0.91). Canonical splice-donor and splice-acceptor variants were separated weakly in rice and *Arabidopsis* (AUC 0.55–0.59; lower 95% bounds above 0.5) and barely in maize (0.51–0.52; $P = 0.048$ for AgroNT only). Start-lost variants were separated only in *Arabidopsis* (AUC 0.60–0.64), and stop-lost variants were scored as less damaging than synonymous ones in rice and maize (AUC 0.22–0.42; Fig. S2).

Supervised probes on frozen GPN, PlantCaduceus and AgroNT hidden states recovered consequence class at 0.57–0.86, but a baseline of codon position and reference codon alone reached 0.91–0.93, exceeding the probe in all nine model–species cells; adding the model's substitution response to this baseline gained at most 0.03 (Fig. 3b; Methods). Consequence class was predictable from codon position and reference codon alone, so this baseline is the probes’ control task (43).

The open-chromatin test asks whether the scores locate regulatory sequence. We used accessible chromatin, which contains much of the sequence that regulates genes (44), in seven contexts: rice root tip, four *Arabidopsis* root preparations, and maize leaf and ear (Fig. 3c). In 19 of the 21 model–context cells the most-constrained non-coding variants were depleted in open chromatin (0.00- to 0.86-fold; significant in 16 of 21 under a within-chromosome circular-shift permutation); the other two were enriched but not significantly (rice GPN, 1.22-fold, $P = 0.055$; PlantCaduceus in crude *Arabidopsis* root tip, 1.07-fold, $P = 0.74$). The scores did not separate variants inside and outside peaks (AUC 0.45–0.50). Alignment-based conservation on the same SNPs was enriched in open chromatin in all five Fig. 3c contexts with a conservation control (1.22- to 2.18-fold; GERP in rice, phyloP in *Arabidopsis*; significant in three). Even in *Arabidopsis*, within GPN’s training clade, GPN’s most-constrained variants were depleted in all four contexts (0.42- to 0.54-fold). Only among the 7% of maize intragenic non-coding SNPs aligned across angiosperms did the depletion reverse: there the most-constrained 1% of every score was enriched in open chromatin, mostly through non-coding exonic SNPs, and GERP’s top 1% was enriched 9.3- to 10.1-fold ($P \leq 0.002$; Fig. S3d), whereas across all intragenic non-coding SNPs GPN and PlantCaduceus remained depleted (Fig. S3b). Each model’s most-constrained variants were under-represented upstream of genes, where open chromatin concentrates, and over-represented in distal intergenic sequence (Fig. S3a).

## Scale 3: the scores do not reach trait association

Gene-level scores were nearly unrelated to GWAS statistics in all three species (Fig. 4a; Table S2). Genes with more SNPs reach larger GWAS statistics (Spearman $\rho$ between a gene’s SNP count and its strongest association, 0.28–0.32 in rice, 0.34–0.38 in *Arabidopsis* and 0.50–0.51 in maize), so we also controlled for SNPs per gene and gene length: the correlations were then negative in 66 of 70 model–trait cells across the three species (gLM scores are lower for more-constrained variants), so more-constrained genes were slightly more strongly associated; the four exceptions were in *Arabidopsis* (partial $\rho$ 0.001–0.007). Across traits, the mean absolute Spearman correlation ($|\rho|$) was 0.017–0.029 in rice for the three core models (0.015–0.024 for PlantCAD2 and the grass-trained GPN; 222 accessions, five texture traits), and no model–trait cell in Table S2A exceeded $|\rho| = 0.073$, or 0.53% of the variance (0.080 after the control). Median-split odds ratios were 0.90–1.26 (1, no relation).

Variant-level tests agreed (Fig. S4). Among the 1% of rice SNPs most strongly associated with any trait, each model’s most-constrained 1% appeared 0.82–1.10 times as often as expected after matching allele frequency, LD and region (within-chromosome circular-shift permutation, $P \geq 0.23$). This included a GPN trained on grasses, the clade that contains rice (0.99-fold). In rice, PlantCAD2 and the grass-trained GPN did not exceed the three core models at the gene level (Table S2A; in maize the grass-trained GPN was highest, mean $|\rho|$ 0.066) and were not enriched at the variant level (0.99- to 1.04-fold; Fig. S4). GPN-Star, which reads a whole-genome alignment of 18 Brassicales species (45), was tested in *Arabidopsis* on 6,000 randomly drawn genes: its mean $|\rho|$ was 0.019 against 0.022 for GPN on the same genes, and 0.054 (95% interval 0.035–0.073) against 0.017 after controlling for SNPs per gene and gene length, with every trait in the direction of stronger association for more-constrained genes; its scores tracked SNP count more closely ($\rho = 0.22$, against 0.08 for GPN). Alignment conservation, the positive control at Scale 2, was also weak: gene-level partial $\rho$ of 0.05 in rice, 0.03 in *Arabidopsis* and −0.06 in maize (positive here, as conservation is higher at constrained sites: more-constrained genes more associated), and no enrichment of its most-constrained 1% among the most-associated rice SNPs (0.99-fold; SI Appendix, Extended Methods).

Within association loci, the scans and the scores prioritized different variants (Fig. 4b,c). In *Arabidopsis*, rice and maize, the SNP GPN ranked most constrained near the lead SNP was the lead at 0 of 9, 1 of 36 and 0 of 80 independent loci (0.1, 0.6 and 0.03 expected by chance) and was no more associated than a random SNP of its locus (median within-locus percentile 0.30, 0.59 and 0.41); lead SNPs were not significantly more constrained than their neighbors (0.80, 0.49 and 0.46; $P = 0.07$, 0.67 and 0.90). PlantCaduceus (*Arabidopsis*, rice) and AgroNT (rice) gave the same pattern (SI Appendix, Extended Methods). At the two strongest *Arabidopsis* loci, near *FT* and in *DOG1*, the lead SNPs ($-\log_{10} P$ 8.9 and 8.6) ranked in GPN’s top 14% and 28%, whereas GPN’s top SNPs had $-\log_{10} P$ of 0.5 and 0.6 and were in weak LD with the lead SNPs ($r^2$ 0.14 and 0.01).

Nor did hidden states carry the signal. On 1,064 associated rice SNPs (at most 20 per 1-Mb block) and 8,000 region-matched SNPs, with 1-Mb blocks held out, probes reached a mean AUC of 0.50–0.52 for all three models, against 0.70 for a count of nearby SNPs (Fig. S4b).

Embeddings did not improve genomic prediction (Fig. 5a). For all three models, per-accession embeddings built from 100,000 SNPs per species and fitted with random forests fell short of genomic best linear unbiased prediction (GBLUP) on the same SNPs in *Arabidopsis* (mean r 0.57–0.60 versus 0.76) and maize (0.36–0.37 versus 0.51). In rice accuracy was low for every method (GBLUP $r = 0.21$; 222 accessions); the embeddings differed from GBLUP by −0.015 to +0.022, less than a random projection fitted the same way (+0.05 to +0.06). Across the 13 traits, GBLUP accuracy followed SNP heritability (Pearson $r = 0.90$; Table S3; 46, 47), though not among the five rice traits, whose accuracies were all low (0.17–0.30). Within each species, the embedding rarely improved on control projections that kept the genotypes but replaced the hidden states: it exceeded a random projection fitted the same way by more than 0.02 in five of 39 model–trait combinations and the strongest of three controls in one of 39 (Fig. 5a; Fig. S5). More training data did not close the gap (Fig. 5b): from 100 to 700 *Arabidopsis* accessions, each embedding stayed below GBLUP and below its random projection or 0.005 above it (GPN at 100 accessions).

## The gLM × LD enrichment comes mostly from LD

Combining GPN scores with LD has been reported to enrich GWAS hits in *Arabidopsis* (13). We recomputed this enrichment with the catalog's genotype matrix and decomposed it (Fig. 5c,d). Among 510,590 SNPs of the AraGWAS Catalog (15,891 hits), the top 1% of the combined GPN × LD score (LD-weighted absolute GPN scores; Methods) was enriched for hits with an odds ratio of 18.2, against about 18 reported (13). Ranking by the LD score alone gave an odds ratio of 10.9, against about 11 reported (13), and by GPN alone 1.2. In a joint (additive) logistic model the LD term had an odds ratio of 1.80 per standard deviation and the GPN term 1.10 (95% interval 0.99–1.19). In mixed-model scans of our rice, *Arabidopsis* and maize panels, the gLM term was 0.95–1.00 per standard deviation for every model (additive model; Fig. 5d). Across the catalog and the three panels, on the SNPs each model scored, the gLM term ranged from 0.95 to 1.10 per SD (Fig. 5d).

## The clade-matched model has higher coding enrichment in every species but only slightly higher trait association

To ask whether the scales move together, we changed the training clade and measured coding enrichment and gene-level trait association on identical variants in all three species (Fig. 6a). GPN is trained on Brassicales, so it is out of clade in rice and maize and in clade in *Arabidopsis*; we re-scored the same gene-body SNPs with a GPN of the same architecture family trained on grasses (rice, 221,733 SNPs within gene models; *Arabidopsis*, 526,918; maize, 2,223,981). Coding enrichment was higher for the clade-matched model in every species. The grass-trained model’s most-constrained 1% was concentrated in coding sequence 2.88-fold against 2.40-fold for the Brassicales model in rice (+20%, 95% interval +15% to +24% from paired resampling of 1-Mb blocks; changes are from the Brassicales to the grass-trained model) and 2.88- against 2.00-fold in maize (+44%, +33% to +55%), but 1.10- against 1.92-fold in *Arabidopsis* (−43%, −45% to −41%), where it is the out-of-clade model. Gene-level trait association, controlled for SNPs per gene and gene length, was also higher for the clade-matched model in maize (mean $|\rho|$ 0.073 against 0.055; +34%, +21% to +46%) and in *Arabidopsis* (0.017 against 0.003 for the grass-trained model; −82%, −86% to −25%), but not detectably in rice (0.010 against 0.012; −16%, −53% to +51%). In rice, on the 197,803 gene-body SNPs tested for association and scored by all five models, the grass-trained model’s most-constrained variants were not enriched among trait-associated SNPs (0.99-fold, against 0.87-fold for the Brassicales model).

A comparison across species, by contrast, does not isolate the training clade (Fig. S6). In *Arabidopsis*, which lies inside GPN’s training clade, the most-constrained 1% of non-coding SNPs scored by all three models had 3.46 times the intergenic share of all non-coding SNPs under GPN, against 1.17-fold in rice. PlantCaduceus (2.52- against 1.24-fold) and AgroNT (2.69- against 1.30-fold) also rose, although both were trained on genomes that include rice and *A. thaliana*. Across this change of species, trait association stayed low for all three models (mean $|\rho|$ 0.014–0.029).

Coding enrichment changed by 20% to 44%. Where trait association changed detectably it moved the same way (+34% in maize, −82% in Arabidopsis), but it stayed below $|\rho| = 0.08$ in every case. The larger grass-trained GPN (93.1 against 65.9 million parameters) was the weaker model in *Arabidopsis*.

## The most-constrained variants are concentrated among rare variants

Our association scans tested common variants (Fig. 1b). The Arabidopsis and maize association sets were restricted to minor allele frequency (MAF) $\geq$ 5% and the rice set to $\geq$ 1%, and 96% of the 1,465 rice SNPs significant at a 5% false discovery rate (all for resilience) had MAF $\geq$ 5%, against 69% of all tested SNPs.

The most-constrained variants were concentrated among rare variants (Fig. 6b). In *Arabidopsis* and maize, we scored 160,000 SNPs from the full 1001 Genomes call set and from a 1,493-accession maize call set, 40,000 in each of four frequency bins; in rice, 90,000 SNPs called in 320 accessions. In all three species and for every model, the most-constrained 1% was over-represented among variants below 1% frequency (1.09 to 1.45 times the 1% expected if scores were unrelated to frequency) and under-represented among those at 5% or above (0.35 to 0.73 times), the range the association panels tested. Comparing the rarest bin (MAF $< 0.5\%$ in *Arabidopsis* and maize; in rice, 2–3 of 320 accessions homozygous for the minor allele, about 0.6–0.9%) with the most common (MAF $\geq 5\%$; in rice, $\geq 16$ of 320), the odds ratio for the five models was 1.38–3.95 in *Arabidopsis* (lowest for the grass-trained GPN, which is out of clade there), 1.76–2.75 in rice and 2.80–5.68 in maize, with every lower 95% bound above 1, and the pattern held when variants were oriented by the minor allele (Fig. S7). Among frequency-matched common rice variants, the most constrained were still not enriched among associated ones (Fig. S4).

# Discussion

The plant gLMs we tested read sequence grammar, but their scores separated only the most severe molecular consequences, largely did not locate regulatory sequence and were nearly unrelated to trait association; the GPN trained within the target clade had higher coding enrichment in every species while trait association stayed small. Their most-constrained variants were concentrated among rare variants, which our association scans excluded, but they did not mark trait-associated rice variants even among common ones, so the gap to traits is not only a matter of allele frequency. Alignment conservation was similarly weak there, so the limit is not specific to single-sequence models. The limit at the scale of molecular consequence parallels what benchmarks of human DNA foundation models have found (35, 36). Our results show a similar limit for complex traits in plants.

This reading is consistent with positive reports. Combining GPN with LD enriched GWAS hits in *Arabidopsis* (13). When we recomputed it, the enrichment came mostly from LD (Fig. 5c,d). Causal-variant benchmarks found documented causal SNPs among the top-scored variants of a locus (14). Those are variants of large effect, and in our data the scores were strongest for the most severe molecular consequences. The scores are computed without allele frequency, yet selection couples the two, so a score can find large-effect variants and still miss the common, small-effect variation behind quantitative traits. Constraint and functional annotation have improved genomic prediction in maize and cassava (26–28) by modeling deleterious burden, dominance or functional classes of variants, not by tracking GWAS signal, so these gains are compatible with the weak association we observed. Limited mapping resolution is unlikely to explain the weak association: LD decayed to half its short-range value within about 3–4 kb in *Arabidopsis* but extended beyond 500 kb in the rice panel (Fig. S7a), and gene-level $\rho$ was at most 0.04 in absolute value in both (Fig. 4a). In humans, the alignment-aware GPN-Star enriched common-variant heritability and improved rare-variant tests (45), so constraint can inform common variants given alignments and biobank-scale data; apart from GPN-Star in *Arabidopsis*, the plant models we evaluated read one sequence without an alignment, and our panels were breeding-scale. The negative relation between constraint and frequency is consistent with the variants these scores rank highest being over-represented among rare variants; it does not imply that constrained common variants carry no heritability.

For variant prioritization, the scores can flag variants with severe molecular consequences, for example within a mapped interval or among editing targets, but cannot indicate which variant affects a trait. That requires association or functional evidence. At rice *Wx*, GPN and PlantCaduceus flagged different severe variants, the intron-1 splice donor and an exon-6 missense variant (top 0.25% and 0.01% genome-wide). The panel’s strongest texture association marked the glutinous accessions and was in LD with the missense variant (Fig. S8); the scores alone did not indicate which, if either, underlies the trait difference, and the glutinous allele itself, a 23-bp duplication in exon 2, is an indel that SNP scores do not evaluate (Methods). Across association loci in all three panels, GPN’s top SNP was likewise the lead no more often than chance (Fig. 4b,c), and across genes GPN and PlantCaduceus ranked constraint alike ($\rho = 0.58–0.65$), but GPN’s ranks were nearly uncorrelated with association ranks ($|\rho| = 0.02–0.03$; Fig. S9).

As features, the frozen embeddings rarely improved on control projections of the same genotypes (Fig. 5a; Fig. S5). Reported gains of language-model features over SNP-based prediction, from HyenaDNA and DNABERT-2 rather than the models tested here (22, 23), were measured against deep-learning or previously published baselines, not against GBLUP or projections of the same genotypes on the same splits. Because such projections usually matched or exceeded the embeddings in our panels, part of a gain of this kind could come from the learner rather than the hidden states. In melon, a probe on frozen PlantCAD2 embeddings fell to chance for GWAS-proximal variants once training and test variants came from different LD blocks (48).

The molecular-scale exception, maize non-coding SNPs alignable across angiosperms (Fig. S3d), is consistent with the models ranking deeply conserved regulatory sequence where it exists, but such sites were 7% of the intragenic non-coding SNPs in that panel. Crossing the molecular limit may require training on molecular readouts, as sequence models trained on chromatin state across angiosperms already do (49). Crossing the trait limit may require information that a reference sequence does not contain, such as allele frequency, selection history or multispecies alignment, which GPN-MSA uses (50) and most variant-effect predictors include (51); alignment-based models have since compared favorably with alignment-free ones, including Evo 2, on causal non-coding variants of human Mendelian and complex traits (52). In *Arabidopsis*, the alignment-aware GPN-Star raised partial gene-level association about threefold over GPN, but only to a mean $|\rho|$ of 0.05.

Several limitations bound these conclusions. We compared publicly released models that differ at once in architecture, training species, size, context and tokenization, so a difference between them cannot be attributed to any one of these factors. AgroNT and PlantCAD2 were run with settings other than those recommended for them (Table S4). We evaluated zero-shot scores and frozen representations; fine-tuning on molecular or trait labels is a different question and was not tested. Fine-tuning on trait labels would turn the model into a supervised predictor that must outperform GBLUP from a few hundred accessions. Probe accuracy shows what a representation contains, not what the model uses (53). Molecular consequence was tested with annotated consequence classes and chromatin accessibility in seven contexts, which marks candidate rather than proven regulatory elements; expression QTLs, massively parallel reporter assays and other tissues remain untested. Phenotype panels were of breeding size (222 to about 1,000 phenotyped accessions; Table S1), the scale at which these models would be deployed, whereas the biobank-scale cohorts in which constraint informs common-variant heritability (45) do not exist for most crops. The grass-trained GPN used in the clade comparison is a public checkpoint, and we could not fully document the genomes it was trained on. Complex-trait prediction was not among the stated aims of the three core models (13–15). Our results map how far the zero-shot scores of these models reach in breeding-scale panels.

# Methods

Brief methods follow; full details, including filters, sample sizes and software settings, are in SI Appendix, Extended Methods.

## Panels and variants

**Rice.** 227 temperate *japonica* improved cultivars and landraces, mostly Korean (54), were grown in Suwon in 2020, and five cooked-rice texture traits (hardness, HRD; adhesiveness, ADH; cohesiveness, COH; resilience, RES; springiness, SPR) were measured by two-cycle compression of cooked milled rice (54, 55); 222 accessions remained after genotype quality control; genotypes are 1,254,682 biallelic SNPs on IRGSP-1.0 (56) from the resequencing data of Lee et al. (57). ***Arabidopsis*.** 1001 Genomes accessions (n = 1,135; 58) with 778,619 SNPs (TAIR10; 59) and six flowering and leaf-number traits from AraPheno (60). **Maize.** WiDiv inbreds (n = 1,051; B73 v4; 17,653,087 SNPs, 2,223,981 intragenic) (61–65), with three traits for 229–236 lines of the 282 panel (64) from the Panzea trait matrix (66, 67). Panel SNPs were filtered at minor allele frequency (MAF) $\geq 0.05$ among the genotyped accessions (rice, the 291 accessions of the source set), and rice association used MAF $\geq 0.01$ among the 222. Genomic regions came from each reference annotation, with coding sequence (CDS) taking precedence; panel LD was computed with PLINK 1.9 (68).

## Models and zero-shot scoring

We evaluated GPN (13), PlantCaduceus (14) and AgroNT (15), and added PlantCAD2 (16) and a grass-trained GPN where stated (Table S4); GPN-Star (45) entered only the *Arabidopsis* gene-level test. Model inputs were windows of each species’ reference genome centered on the SNP; every SNP was scored on its own in that context, so a score is a property of the variant and is the same for all accessions. Each variant was scored as $\log P(alt) - \log P(ref)$. Lower values mean the alternative allele is less likely; "most constrained" denotes the lowest 1% of scores, and gene-level scores are the mean over a gene's SNPs. GPN and PlantCaduceus were scored as published; for PlantCaduceus the variant sits one position from where the authors' script places it, which gave nearly identical scores ($r \geq 0.9998$; Table S4, Note 2). AgroNT and PlantCAD2 were scored the same way but with shorter windows and, for PlantCAD2, the small checkpoint (Table S4); with settings closer to their authors', gene-level mean $|\rho|$ changed by at most 0.012 (SI Appendix, Extended Methods).

## Probes, molecular consequence and chromatin

Linear probes (L2-regularized logistic regression; scikit-learn; 69) on frozen hidden states predicted region for 10,000 SNPs per species and codon position for about 2,500 coding SNPs, by fivefold cross-validation and with 1-Mb blocks or (rice) chromosomes held out, against the majority class, one-hot bases, k-mer composition, randomly initialized models and label permutations (43). Consequence classes were assigned by translating reference and alternative codons of protein-coding transcripts, and separation from synonymous variants was measured as the area under the ROC curve (AUC) with 1-Mb block bootstrap intervals; consequence probes were compared with a network trained on codon position and reference codon alone under leave-one-chromosome-out cross-validation. Open chromatin came from the ATAC-seq peak files that the original studies deposited in GEO, for rice root tip and four *Arabidopsis* root preparations and for maize leaf and ear (70, 71; accessions and files in Table S5), used without re-calling peaks; within each species all scores were compared on the same non-coding SNPs, and the open-chromatin share of each score’s most-constrained 1% was tested against 1,000 within-chromosome circular shifts. Alignment-based conservation served as a positive control: GERP++ rejected substitutions (72) in rice (Ensembl Plants; 73) and maize (Kistler et al.; 74), and phyloP (75) in *Arabidopsis* from the 18-species Brassicales alignment (76) with a neutral model fitted by phyloFit (PHAST; 77).

## Trait association and genomic prediction

Association statistics came from GEMMA linear mixed models (v0.98.5; 78) (Table S3); rice SNPs significant at a Benjamini–Hochberg false discovery rate (FDR; 79) of 5% defined the allele-frequency comparison. Gene-level tests correlated each gene’s mean score with its strongest association (Spearman $\rho$; mean $|\rho|$ over traits), raw and as a partial correlation controlling for SNP count and gene length; the variant-level test in rice was stratified by allele frequency, LD and region and tested against circular shifts. Association loci were FDR-significant SNPs (5% within each trait) clumped by LD (PLINK; $r^2 \geq 0.1$ within 250 kb in *Arabidopsis*, 1,000 kb in rice and 500 kb in maize), and within each locus we compared the lead SNP with the SNP GPN ranked most constrained. The LD decomposition used AraGWAS Catalog hits (60) or rate-matched hits in our panels and logistic models of hit status on the absolute score and an LD score (PLINK in our panels; 68), computed for the catalog SNPs from the catalog's imputed genotype matrix (60); the combined GPN × LD score of ref. 13 was the LD-weighted sum of neighboring absolute GPN scores. Glutinous accessions at *Wx* were identified from the exon-2 duplication (80). GBLUP used a VanRaden relationship matrix (81); per-accession embeddings were genotype-weighted sums of hidden states over 100,000 SNPs per species shared with GBLUP, fitted with random forests (main analysis) or ridge regression and compared with control projections that kept the genotypes but replaced the hidden states. Accuracy is the Pearson r of out-of-fold predictions under fivefold cross-validation over random splits, and SNP heritability was estimated by restricted maximum likelihood (REML).

## Clade comparison and rare variants

The Brassicales- and grass-trained GPN scored identical gene-body SNPs with the same protocol, and relative changes in coding enrichment and in $|\rho|$ had paired 1-Mb block-resampled intervals. Rare variants came from separate call sets: the full 1001 Genomes call set, 320 resequenced rice accessions (NCBI BioProject PRJNA1003283; 57) called with bcftools (82), and the MaizeGDB 2024 call set (83; B73 v5; 84), sampled evenly across frequency bins; rare and common SNPs in each model’s most-constrained 1% were compared by odds ratio with 1-Mb block-resampled intervals.

## Statistics, code and data

We report effect sizes with intervals. Because nearby SNPs are correlated, significance for SNP-level enrichments came from 1-Mb block bootstraps or within-chromosome circular shifts rather than from tests that assume independent SNPs; Fisher tests are reported only descriptively. *P* values are not adjusted for multiple comparisons unless a false discovery rate is stated. Cross-validated accuracies are means over folds or random splits as stated. Code, per-SNP scores and analysis tables will be deposited in Zenodo upon publication.

## Competing Interests

The authors declare no competing interest.

## Acknowledgments

This work was supported by the National Research Foundation of Korea (NRF) grant funded by the Korea government (MSIT) (RS-2026-25481613). Pre-trained model weights were obtained from the developers of GPN, the grass-trained GPN, GPN-Star, PlantCaduceus, PlantCAD2 and AgroNT, and public genotype and phenotype resources from the 1001 Genomes Project / AraGWAS Catalog and the Wisconsin Diversity panel; we thank these communities for making their data publicly available. Rice genotypes are from the resequencing data of Lee et al. (57); rice texture phenotypes were measured in this study.

## Data, Materials, and Software Availability

Representative scripts for each analysis step (zero-shot scoring, hidden-state extraction and probing, molecular-consequence and chromatin tests, trait-association tests, LD decomposition, genomic prediction, the clade comparison and the rare-variant analysis) and the figure scripts will be deposited in Zenodo under the MIT license and made public upon publication. The models were used as released (Table S4). Per-SNP scores of all models, the SNP sets used for probing and genomic prediction, gene-level tables and the data behind each figure will be deposited in Zenodo under CC BY 4.0 upon publication. Rice genotypes are from the whole-genome resequencing data of Lee et al. (57). Raw genotype data for the other two panels are available from their original public sources: the 1001 Genomes Project (https://1001genomes.org) for *Arabidopsis*, whose phenotypes are from AraPheno (https://arapheno.1001genomes.org; 60) and whose catalog associations (Fig. 5c,d) are from the AraGWAS Catalog (https://aragwas.1001genomes.org), and the Wisconsin Diversity Panel (WiDiv) for maize; maize rare variants are from the MaizeGDB 2024 high-coverage call set (83). Chromatin-accessibility data are the processed peak files of public GEO records (Table S5): GSE101482 (rice root tip; *Arabidopsis* root tip, root hair and non-hair cells) and GSE120304 (maize B73 leaf and ear). GSE144564 (rice seedlings) was not used because it profiles a different tissue from the root tips analyzed in rice and *Arabidopsis*. Pre-trained model weights for GPN (songlab/gpn-brassicales), PlantCaduceus (kuleshov-group/PlantCaduceus_l32), PlantCAD2 (kuleshov-group/PlantCAD2-Small-l24-d0768), the grass-trained GPN (nberkowitz/gpn_grass), GPN-Star (songlab/gpn-star-tair10-b18-85m) and AgroNT (InstaDeepAI/agro-nucleotide-transformer-1b) are publicly available from the respective Hugging Face repositories.

Rice rare variants were called from the resequencing reads of 320 accessions in NCBI BioProject PRJNA1003283 (57). Maize phenotypes for the 282 panel are from the Panzea trait matrix (traitMatrix_maize282NAM_v15-130212; www.panzea.org) (66). Rice and maize GERP scores are available from Ensembl Plants (73) and from Kistler et al. (74; Dryad, doi:10.5061/dryad.70t85k2); the *Arabidopsis* phyloP scores computed here will be in the deposit. Rice texture phenotypes, their association results and the glutinous status of the accessions are available from the corresponding author on request because they are part of a manuscript under review elsewhere; they will be deposited when that manuscript is published.

doi:10.1126/science.abg5289

# Figures

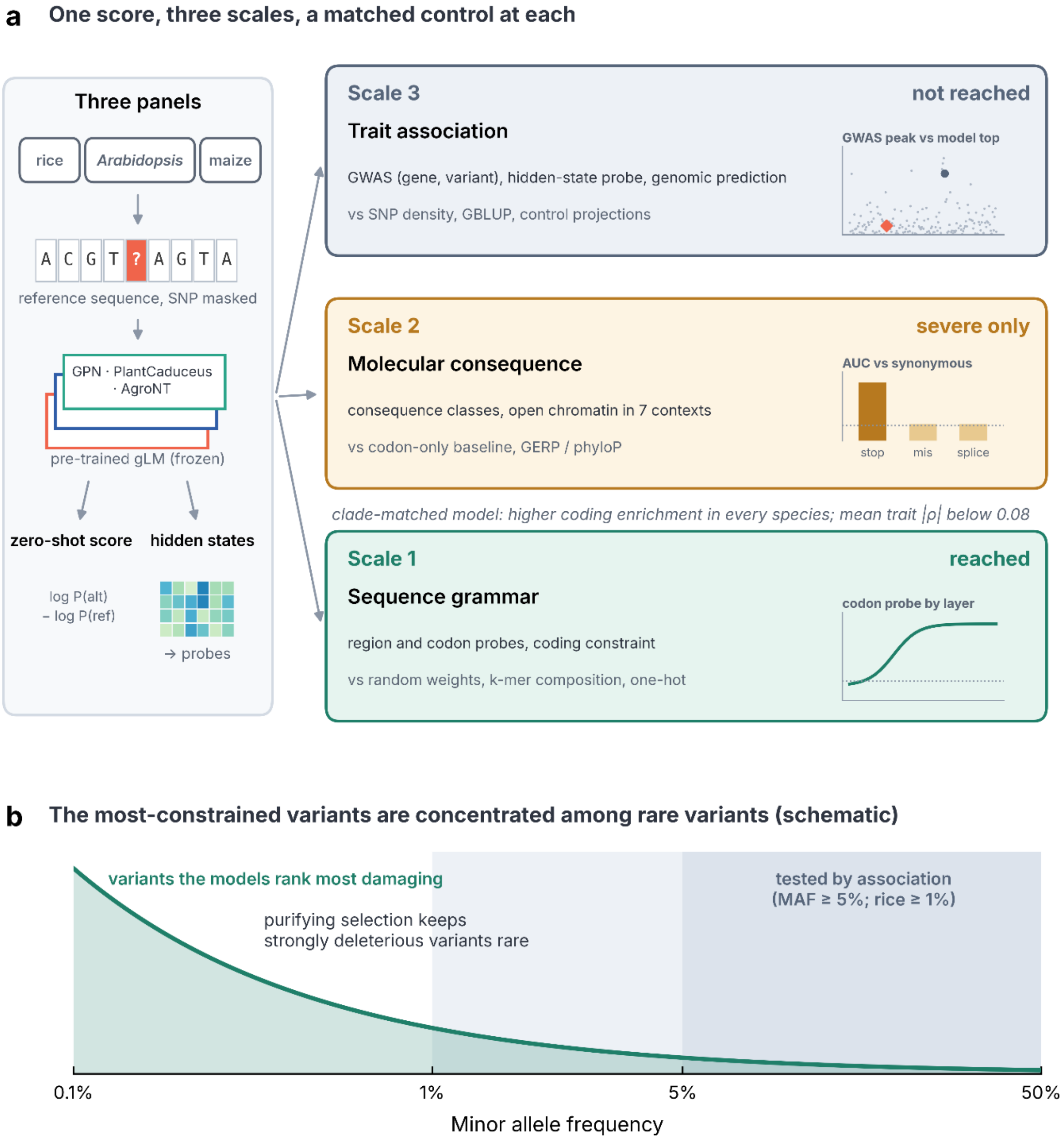

**Figure 1. One zero-shot score followed across three scales.** (a) Three plant gLMs scored each SNP from the reference sequence (masked log-likelihood ratio), and their frozen hidden states were probed. Each scale was tested against a matched control; box colors give the outcome against that control (teal, reached; amber, severe consequences only; slate, not reached). The GPN trained within the target clade had higher coding enrichment in every species and slightly higher trait association in two of three. (b) Schematic of the negative relation between constraint and frequency: purifying selection keeps strongly deleterious variants rare, the models rank them highest, and the association panels test common variants (shaded; MAF $\geq$ 5%, rice $\geq$ 1%). Data in Fig. 6b.

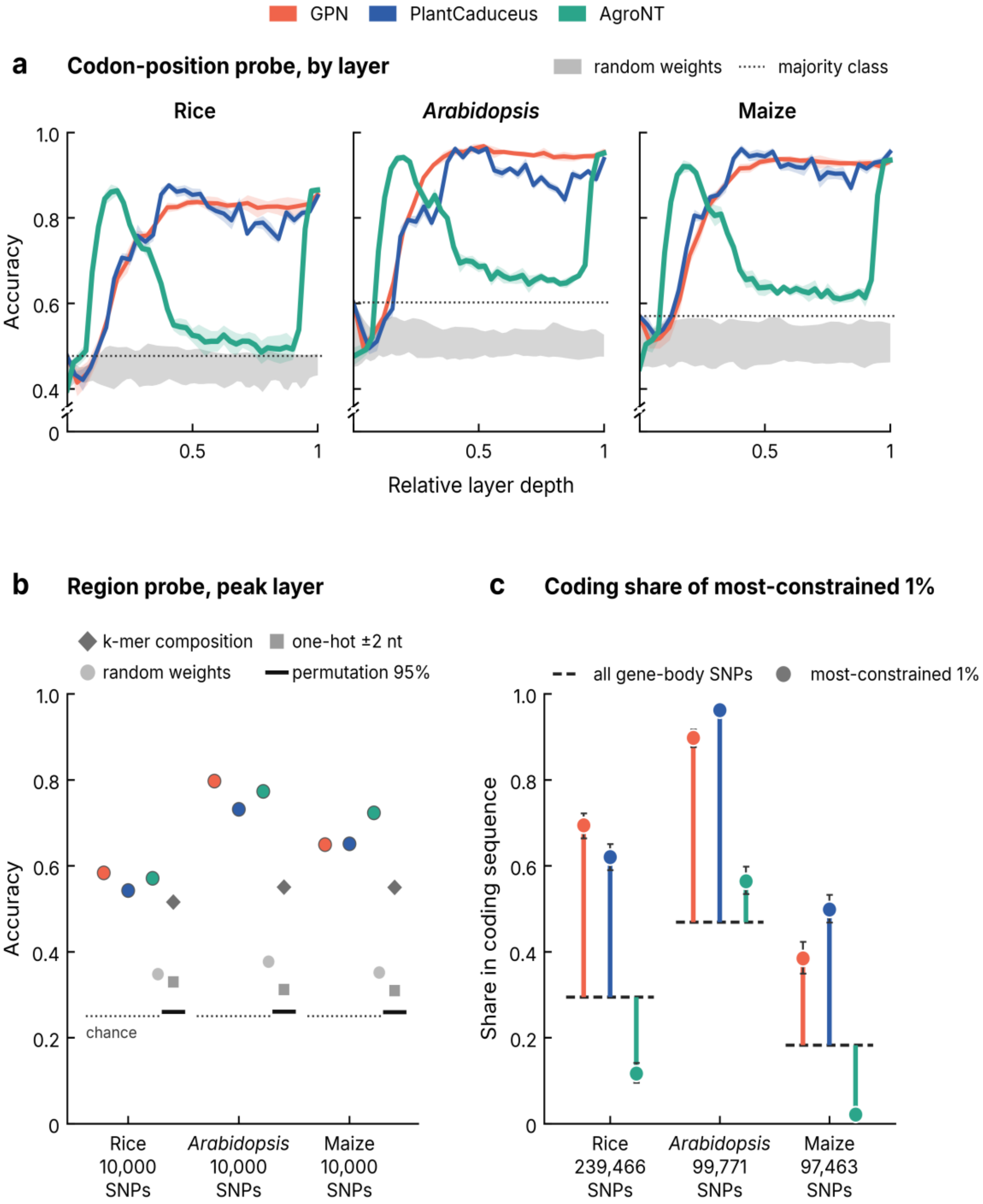

**Figure 2. Scale 1: the models encode sequence grammar.** (a) Codon-position accuracy of linear probes on frozen hidden states, layer by layer, for about 2,500 coding SNPs per species (bands, SD across five folds); dotted, majority class; gray, range of the three architectures with random weights. AgroNT, read at the SNP’s 6-mer token, peaks in early and final layers. (b) Peak accuracy (±SD; bars smaller than the symbols) of the region probe on 10,000 SNPs per species (2,500 per region); gray squares, one-hot encoding of the five central bases; dark gray diamonds, k-mer composition of the input window, and light gray circles, randomly initialized models, and black bars, the 95th percentile of 100 label permutations (each control the strongest of the three in that species); dotted, chance. (c) Coding share of each model’s

most-constrained 1% of gene-body SNPs (coding sequence, untranslated regions, non-coding exons and introns) (points, 95% intervals from 1-Mb block resampling) against the share among all gene-body SNPs (dashed); numbers, gene-body SNPs scored (rice, all 239,466, with AgroNT on 238,899; *Arabidopsis* and maize, a random sample of 100,000 gene-body SNPs, 99,771 and 97,463 scored by all three models).

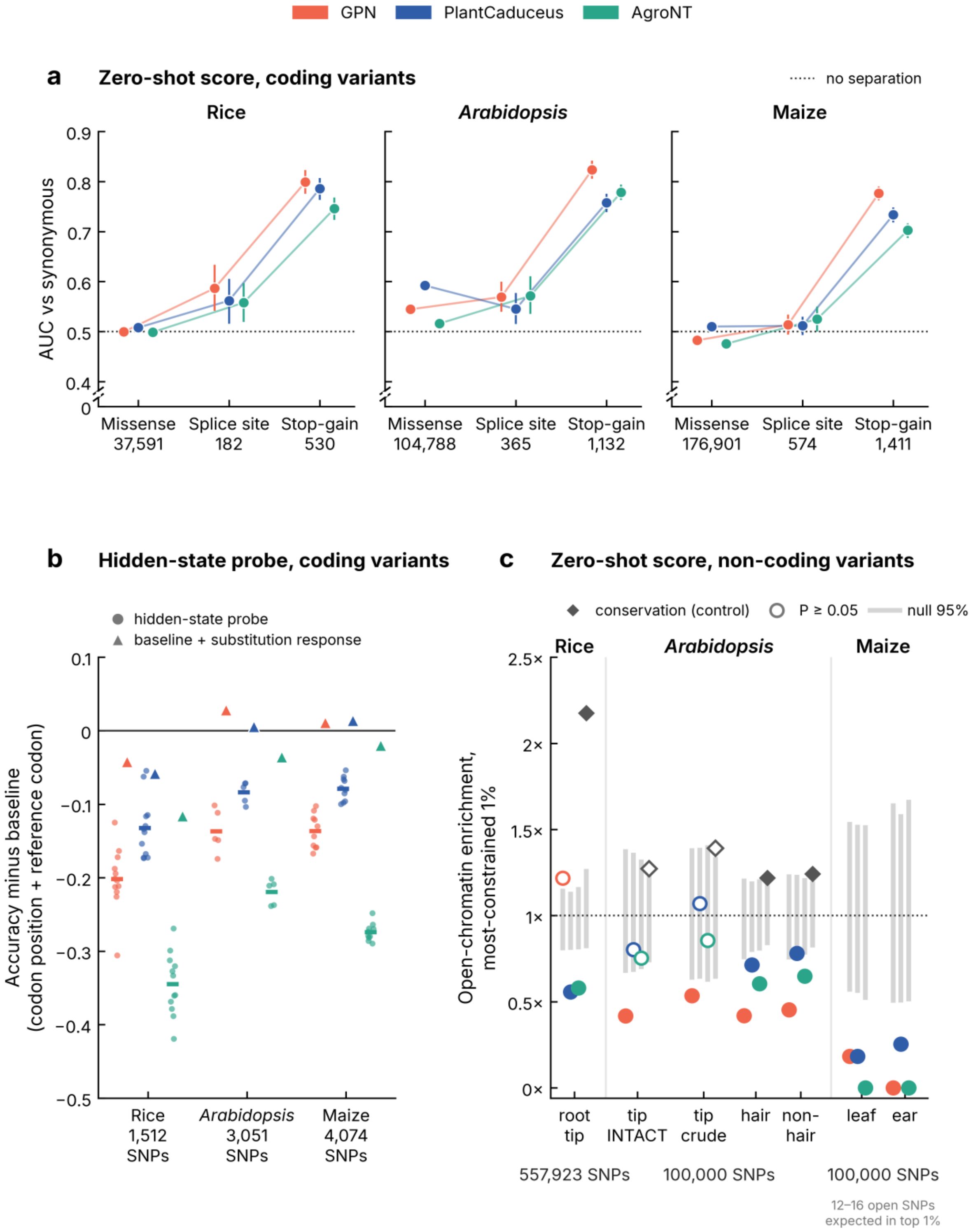

**Figure 3. Scale 2: the scores separate only the most severe consequences.** (a) AUC for separating missense, canonical splice-site (donor and acceptor) and stop-gain variants from synonymous variants in each species (bars, 95% intervals from 1-Mb block resampling);

numbers, variants per class scored by all three models (AgroNT’s count; GPN and PlantCaduceus scored up to 0.3% more coding variants and 538 and 1,031 splice-site variants in *Arabidopsis* and maize). (b) Accuracy of supervised consequence probes on GPN, PlantCaduceus and AgroNT hidden states minus that of a baseline using only codon position and reference codon (line at 0), on class-balanced coding SNPs (points, held-out chromosomes; bars, means); triangles, the baseline with the model’s response to the substitution added. (c) Open-chromatin share of each score’s most-constrained 1% of non-coding SNPs relative to all non-coding SNPs. Gray bars, 95% range under circular shifts of the open-chromatin labels, one per score; open symbols, $P \geq 0.05$; diamonds, GERP (rice) or phyloP (*Arabidopsis*) as positive controls. In maize only 12 to 16 open variants were expected in each top 1%, enough to show depletion but not to rank models. Within each species all scores used the same SNPs (numbers; AgroNT, 99,999 and 99,967 of the 100,000 in *Arabidopsis* and maize): rice, non-coding SNPs with a GERP score; *Arabidopsis* and maize, a shared random sample of 100,000 non-coding SNPs (maize, drawn from the composition-matched set).

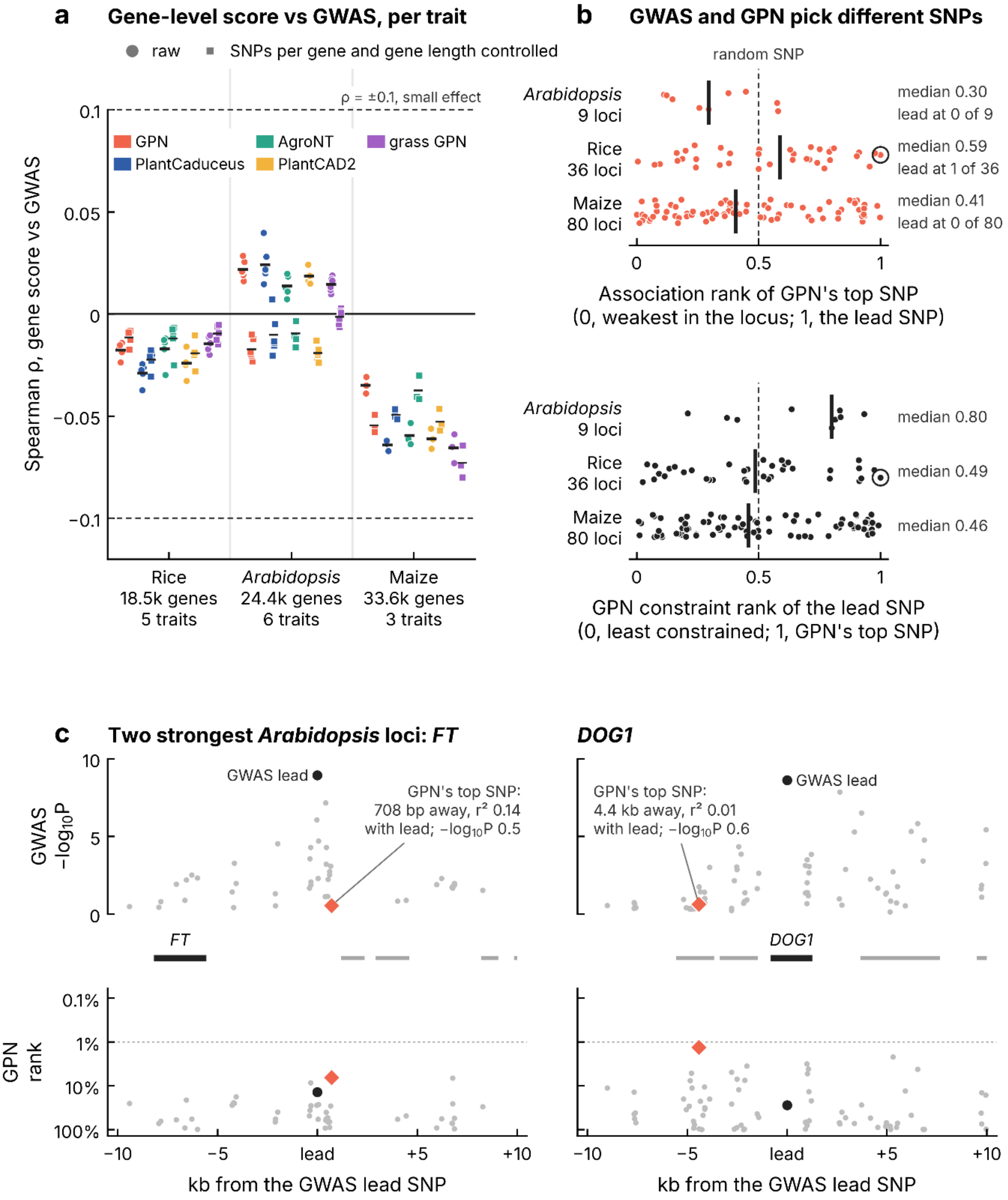

**Figure 4. Scale 3: the scores do not reach trait association.** (a) Spearman correlation between gene-level scores and GWAS statistics for each trait, raw (circles) and controlled for SNPs per gene and gene length (squares; partial correlation) (points; bars, means); dashed, $\rho = \pm 0.1$, a conventional small effect; numbers, genes (largest over traits) and traits. (b) At each independent association locus (FDR-significant SNPs clumped by LD; 9 in *Arabidopsis*, 36 in rice, 80 in maize), the association rank, within ±10 kb (*Arabidopsis*), ±70 kb (rice) or ±180 kb (maize) of the lead SNP, of the SNP that GPN ranked most constrained (top, orange; 1, the lead SNP), and the GPN constraint rank of the lead SNP (bottom, black; 1, GPN’s top SNP) (0, lowest; points, loci; bars and numbers, medians); dashed line, 0.5, expected for a random SNP of the locus; circled, the locus at which GPN’s top SNP is the lead; right of the top panel, the number of such loci in each species. (c) The two strongest *Arabidopsis* loci, 5.6 kb from *FT* and within *DOG1*: strongest association over the six traits (top) and genome-wide GPN constraint rank (bottom; dashed, top 1%) of the SNPs within 10 kb of the lead SNP; black circle, the lead SNP; diamond, the SNP GPN ranked most constrained, with its distance from the lead, its LD with the lead ($r^2$, PLINK) and its $-\log_{10} P$; gene models between (named gene in black).

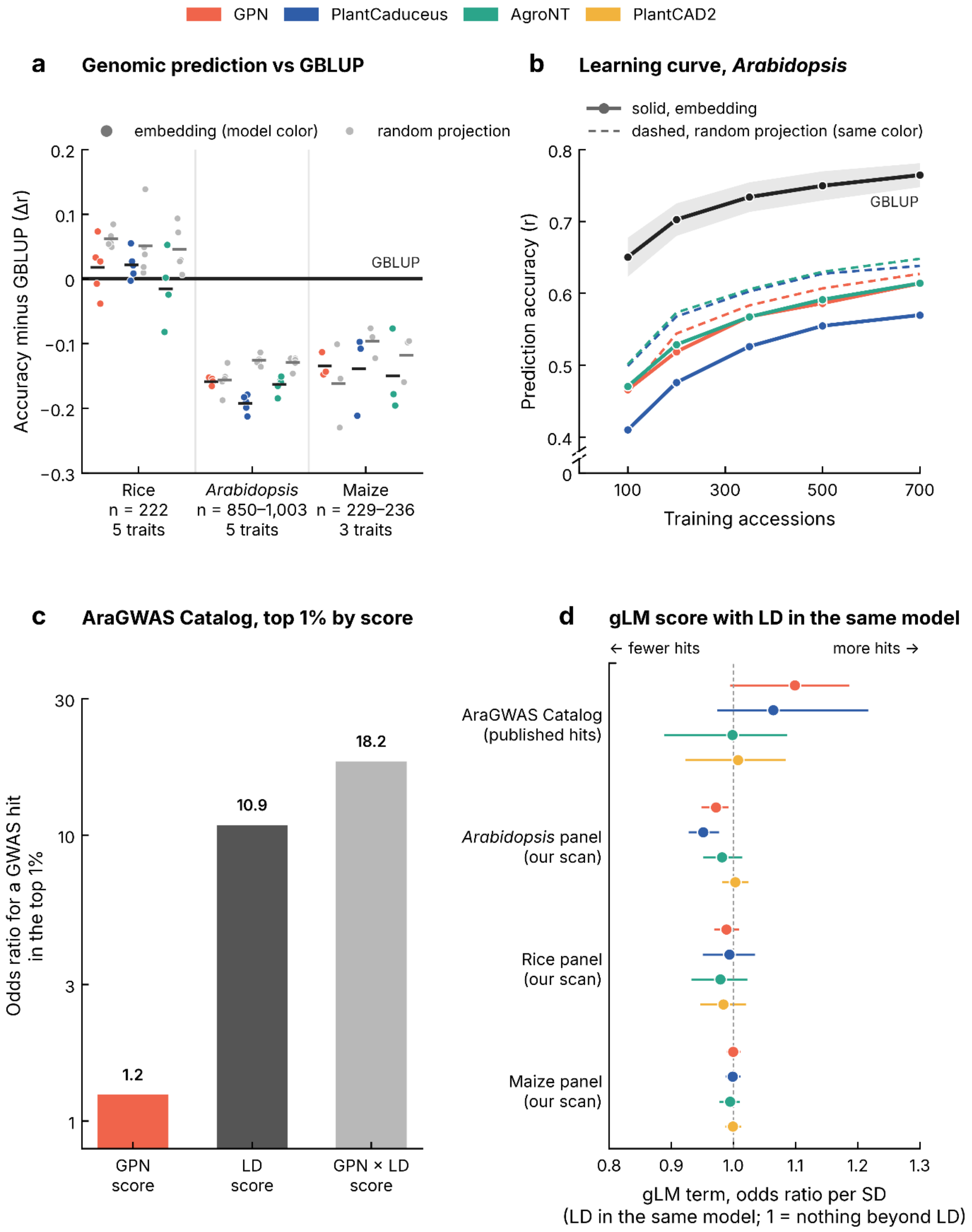

**Figure 5. Scale 3: embeddings do not improve genomic prediction, and the gLM × LD enrichment comes mostly from LD.** (a) Genomic-prediction accuracy minus that of GBLUP, trait by trait, on 100,000 shared SNPs, for random forests on each model’s embedding (colored; bars, means) and on a random projection of the same genotypes (gray);

line, GBLUP. Comparison with the strongest of all three control projections is in Fig. S5. (b) Prediction accuracy across *Arabidopsis* training sizes for random forests on each model’s embedding (solid) and on a random projection of the same genotypes (dashed, same color), and for GBLUP (black; band, SD across replicates); 200 accessions held out, ten random splits, four traits phenotyped at every size; from 100 to 700 accessions GBLUP rose from 0.65 to 0.76, the embeddings from 0.41–0.47 to 0.57–0.61 and their random projections from 0.46–0.50 to 0.63–0.65. (c) Odds ratio for AraGWAS Catalog hits (510,590 SNPs, 15,891 hits) in the top 1% ranked by absolute GPN score, LD score, or the combined GPN × LD score (LD-weighted sum of neighboring absolute GPN scores; Methods). (d) Odds ratio per SD (95% interval from 1-Mb block resampling) of the gLM term in an additive logistic model with LD score, for each model in the catalog and in our three panels, with hits rate-matched to the catalog. Each model is tested on the SNPs it scored (Table S4, Note 4): in the catalog, models other than GPN on the 103,800 catalog SNPs present and scored in the 1001 Genomes panel (PlantCAD2, 69,393; AgroNT, 31,323); in the *Arabidopsis* panel, AgroNT on coding SNPs and PlantCAD2 on gene-body SNPs; in rice, PlantCAD2 on SNPs within gene models; in maize, each of the four models on all intragenic SNPs. On the 69,393 catalog SNPs scored by GPN, PlantCaduceus and PlantCAD2, the largest gLM term was 1.09 per SD (PlantCaduceus). With PlantCAD2 in its authors' setting it was 1.09 (SI Appendix, Extended Methods). In the catalog the largest term was 1.10 (GPN) and every interval included 1. In our panels the largest term was 1.00, and two intervals lay below 1 (GPN and PlantCaduceus in Arabidopsis, 0.97 and 0.95). PlantCAD2 appears only in d.

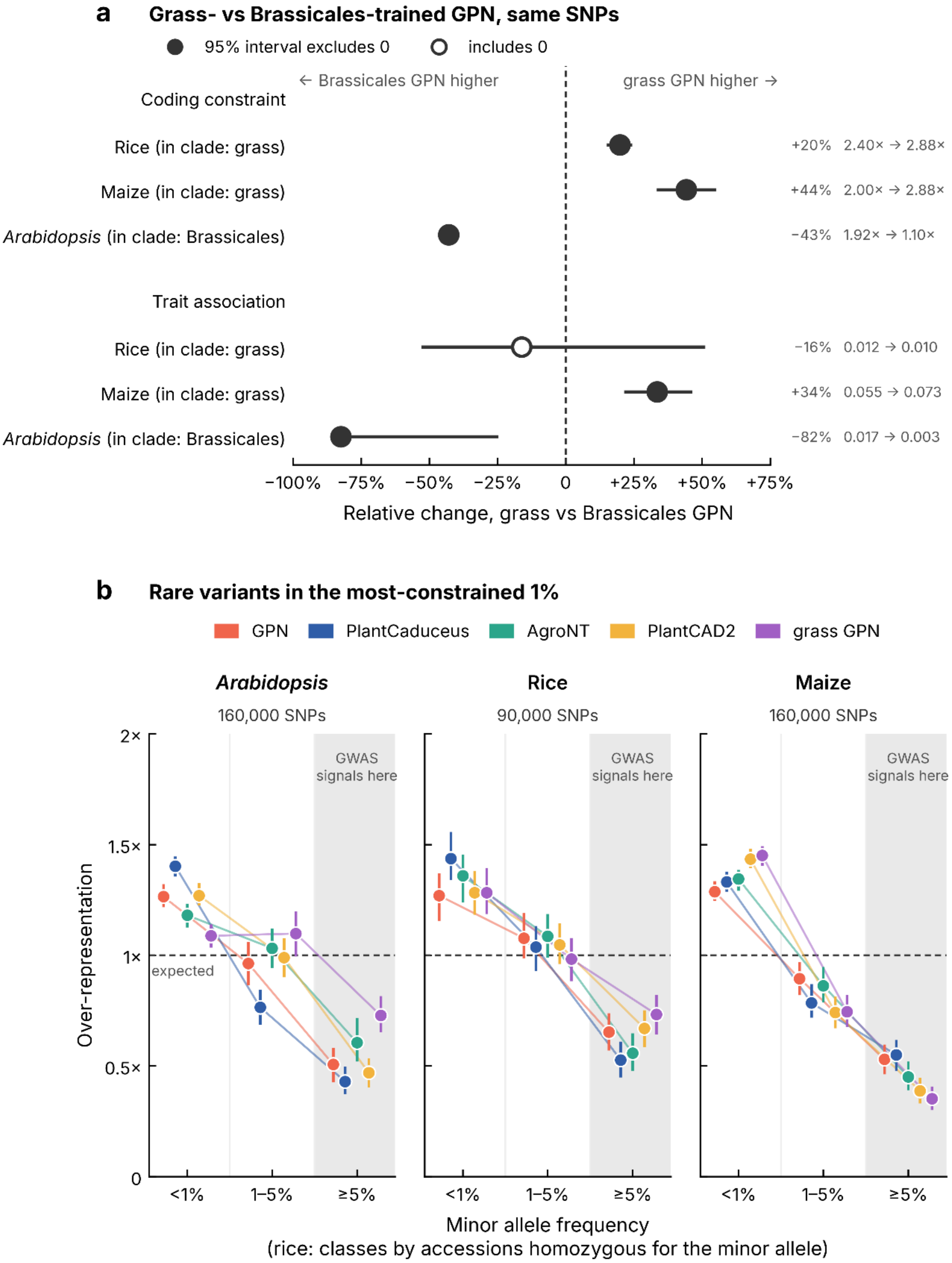

**Figure 6. The clade-matched model has higher coding enrichment in every species, and the most-constrained variants are concentrated among rare variants.** (a) Relative change from the Brassicales- to the grass-trained GPN, on identical gene-body SNPs in each species, in the coding-sequence enrichment of the most-constrained 1% and in mean $|\rho|$ with GWAS controlled for SNPs per gene and gene length; the Brassicales model is in clade for

*Arabidopsis*, the grass model for rice and maize (paired 95% intervals from 1-Mb block resampling; open symbol, interval includes zero; numbers, values for the Brassicales and grass models). Without the control, mean $|\rho|$ was 0.035 (Brassicales) and 0.066 (grass) in maize, 0.022 and 0.014 in *Arabidopsis*, and 0.018 and 0.015 in rice. (b) Over-representation of each frequency class in each model’s most-constrained 1% (bars, 95% intervals from 1-Mb block resampling); dashed, 1× expected if scores ignored frequency; gray, MAF ≥ 5%, where the association panels detect signals (*Arabidopsis* and maize filtered at 5%; 96% of the 1,465 rice SNPs significant at a 5% FDR). *Arabidopsis* and maize, MAF among 1,135 and 1,493 accessions (< 1% pools the < 0.5% and 0.5–1% bins); rice, classes of 2–3, 4–15 and ≥ 16 of 320 accessions homozygous for the minor allele (about MAF < 1%, 1–5% and ≥ 5%). Five models in each species.

# SI Appendix: Scale-Resolved Diagnostics Reveal the Operational Boundaries of Plant Genomic Language Models

**Dasol Kim, Yoon Kyung Lee, Hee-Jong Koh and Tae In Ahn**[*]

Department of Agriculture, Forestry and Bioresources, College of Agriculture and Life Sciences, Seoul National University, Seoul 08826, Republic of Korea

Reference numbers refer to the reference list of the main text.

# SI Appendix: Extended Methods

## Panels and variants

**Rice.** 227 temperate *japonica* improved cultivars and landraces, mostly Korean (54), grown at the Seoul National University farm in Suwon in 2020. Milled rice (5 g; rice-to-water ratio 1:1.25) was cooked as described (54, 55) and compressed twice to 80% strain at 1 mm $s^{-1}$ with a 20-mm cylindrical probe on a texture analyzer (TX-700, Lamy Rheology), and five texture traits (hardness, HRD; adhesiveness, ADH; cohesiveness, COH; resilience, RES; springiness, SPR) were averaged over five replicates per accession; four accessions with low inbreeding coefficients (0.011–0.478; PLINK) and one whose genotype matched another cultivar were excluded, and the remaining 222 accessions were used for association and prediction. ***Arabidopsis*.** 1001 Genomes accessions ($n = 1,135$; 58) with 778,619 biallelic SNPs at MAF $\geq 0.05$ and missingness $\leq 10\%$ (TAIR10; 59); association used six traits with one value per accession (flowering time at 10 °C and 16 °C, days to visible flower buds and to the first open flower, and cauline and rosette leaf numbers; 850–1,003 accessions; AraPheno; 60) and prediction the five other than days to visible buds. **Maize.** WiDiv inbreds ($n = 1,051$; B73 v4; 17,653,087 SNPs at MAF $\geq 0.05$ and missingness $\leq 10\%$, of which 2,223,981 intragenic) (61–65), with phenotypes for 229–236 lines of the 282 panel (64) from the public Panzea trait matrix (v15-130212; 66), averaged over the environments in which each trait was scored (days to silk, 10; plant height, 11; kernel starch by near-infrared spectroscopy, 7; 67). Panel LD (Fig. S7a; Table S1) was computed with PLINK 1.9 (68) as $r^2$ between all pairs within 500 kb among 40,000 SNPs drawn at random from each panel (rice, 222 accessions; *Arabidopsis*, 1,135; maize, 1,051, genome-wide SNPs) and averaged in distance bins; the half-decay distance is where mean $r^2$ first fell to half its value within 1 kb. Allele-frequency spectra are in Fig. S7b.

## Models and zero-shot scoring

We evaluated GPN (13), PlantCaduceus (14) and AgroNT (15), and added PlantCAD2 (16) and a grass-trained GPN (Hugging Face nberkowitz/gpn_grass) for the gene- and variant-level association tests (PlantCAD2 also for the LD decomposition), the clade comparison and the rare-variant analysis (model details in Table S4). GPN-Star (45) could not be applied in rice, for which no checkpoint is available, or in maize, whose released checkpoint (gonzalobenegas/gpn-star-maize-v1) is distributed without the species list or alignment it reads. It scored the 122,111 panel SNPs in 6,000 randomly drawn *Arabidopsis* genes with its *Arabidopsis* checkpoint (gpn-star-tair10-b18-85m) and the authors’ variant-effect pipeline, and entered only the gene-level association test. Accession sequences were not constructed, so the scores do not reflect other variants on the same haplotype, insertions–deletions or structural variants; accessions entered only through their genotypes (the association statistics and the genotype-weighted embeddings). Each variant was scored as $\log P(\text{alt}) - \log P(\text{ref})$: at the masked variant position for the masked models and at the masked 6-mer token containing the variant for AgroNT (readout position, strand handling and exceptions in Table S4). This is the published zero-shot score of GPN and PlantCaduceus, read at position 256 of the 512-bp window for every masked model (the GPN convention), one position from the PlantCaduceus authors’ script (Table S4, Note 2). AgroNT’s authors compared five scores on 6,000-bp windows without fixing one; we used the masked log-likelihood ratio shared with the other models, on 3,000-bp windows so that tokenized windows stayed within the model’s 1,024-token input. PlantCAD2 was scored with its small checkpoint on 512-bp windows, as for PlantCaduceus, whereas its authors recommend larger checkpoints and at least 2,048 bp. Both departures were checked in rice and in maize by re-scoring SNPs that enter the gene-level test. With the medium PlantCAD2 checkpoint on 2,048-bp windows (the authors’ zero-shot workflow; 225,723 SNPs), the gene-level mean $|\rho|$ was 0.028 against 0.024 (0.022 against 0.019 after controlling for SNPs per gene and gene length; Spearman $\rho$ between the two sets of SNP scores, 0.85), and on the 69,393 catalog SNPs of the LD decomposition its gLM term was 1.09 per SD (95% interval 1.00–1.19) against 1.01. With AgroNT on 5,994-bp windows (236,978 SNPs, 197 of them over the token limit and unscored), the gene-level mean $|\rho|$ was 0.019 against 0.017 (0.015 against 0.012 after the control; $\rho$ between the two sets of SNP scores, 0.87). The partial correlations of all five traits stayed negative in both models. In maize, AgroNT was re-scored on 5,994-bp windows for the 410,116 panel SNPs of 6,000 randomly drawn genes: the gene-level mean $|\rho|$ was 0.057 against 0.045 on the same genes (0.027 against 0.023 after the control; $\rho$ between the two sets of SNP scores, 0.86), and the partial correlations of the three traits were negative in both settings. PlantCAD2 in its authors’ setting, scored on the same 410,116 SNPs, gave 0.050 against 0.046 (0.038 against 0.037 after the control; $\rho$ between the two sets of SNP scores, 0.85), and the partial correlations of the three traits stayed negative. Models were compared only through ranks, enrichments and correlations.

## Probing frozen representations

Hidden states were extracted from the same reference windows, at every layer, for 10,000 SNPs per species (2,500 per region; about 2,500 coding SNPs for codon position) with weights frozen, at the SNP position for GPN and PlantCaduceus and at the 6-mer token containing the SNP for AgroNT. The region probe used this region-balanced sample so that chance was 0.25 in every species; the coding share of the most-constrained 1% (Fig. 2c) was instead measured on unstratified gene-body SNPs (rice, all scored gene-body SNPs; *Arabidopsis* and maize, a random sample of 100,000), because it is compared with the natural coding share. Gene-body SNPs were those in CDS, UTRs, introns or other exons of annotated genes (the maize RefSeq annotation has no UTR features, so its non-CDS exons stand in for UTRs); restricting to protein-coding genes changed the coding-share enrichment by at most 0.03-fold. An L2-regularized logistic regression ($C = 1$, not tuned; scikit-learn; 69) predicted region (four classes) and codon position (three classes; 2,493–2,497 CDS SNPs per species). Accuracy was estimated by stratified fivefold cross-validation and with 1-Mb blocks held out (all species) or whole chromosomes held out (rice), using identical folds for all models. Association was probed on SNPs with minimum GEMMA $P < 10^{-3}$ in the rice panel (2,000 drawn, of which 1,064 remained after keeping at most 20 per 1-Mb block) and 8,000 region-matched non-associated SNPs, by AUC with 1-Mb blocks, random SNPs or whole chromosomes held out (Fig. S4b), against a count of SNPs within 10 kb.

## Molecular consequence

Coding SNPs were classified as synonymous, missense, stop-gain, start-lost (in an ATG start codon) or stop-lost by translating reference and alternative codons of protein-coding transcripts, with stop-to-stop changes excluded from synonymous (each SNP took its class from one transcript containing it; translating every transcript, 0.2–2.3% of coding SNPs differed in class between transcripts, and giving each its most severe class changed AUCs by at most 0.007); splice-site SNPs were those in the two intronic bases at either end of an intron of a protein-coding transcript (canonical donor and acceptor) and not coding in any transcript; consequence probes used three balanced classes (synonymous, missense, stop-gain; chance 0.33). In maize, the GPN-scored intergenic SNPs were combined with a random draw of intragenic non-coding SNPs to match the intergenic share of non-coding SNPs in the panel (89%; 177,443 intragenic SNPs added to 1.5 million intergenic). Fig. 3c compared all three models on a random sample of 100,000 SNPs from this set and, in *Arabidopsis*, from the 531,251 non-coding SNPs; PlantCaduceus (maize) and AgroNT (both species) were scored on these samples with the protocols above, and re-scoring 300 SNPs that already had scores reproduced them ($r \geq 0.9999$). Separation from synonymous variants was measured as AUC with 95% intervals from 1,000 bootstrap resamples of 1-Mb blocks. On coding SNPs with alignment conservation (described below) and scores from all three models, conservation gave AUCs of 0.54–0.65 for missense and 0.59–0.66 for stop-gain variants, against 0.47–0.59 and 0.72–0.91 for the models; for missense its interval lay above every model’s in every species. Supervised consequence probes (a network with one hidden layer of 128 units on standardized GPN, PlantCaduceus and AgroNT reference hidden states; AgroNT at the 6-mer token containing the SNP, layer 22, as for the embeddings) on class-balanced sets (rice 1,512, *Arabidopsis* 3,051, maize 4,074 SNPs) were trained with leave-one-chromosome-out cross-validation and compared with the same network trained on codon position and reference codon alone; the model’s response to the substitution (reference minus alternative hidden state) was then added to that baseline and tested the same way. Open chromatin came from the processed ATAC-seq peak files that the original studies deposited in GEO (70, 71; accessions and files in Table S5): HOMER peaks of each replicate for rice root tip and four *Arabidopsis* root preparations, and the filtered accessible chromatin regions (ACRs) for maize leaf and ear. Raw reads were not realigned and peaks were not re-called; we kept the peaks on the nuclear chromosomes and, in rice and *Arabidopsis*, called a SNP open when it lay inside a peak in both replicates. As a check of each file, 31–37% of rice, 36–53% of *Arabidopsis* and 35–36% of maize peaks lay within 500 bp of an annotated gene start, against 9%, 21% and 2% of random positions (peak centers; ACR summits in maize). We measured the share of each score’s most-constrained 1% of non-coding SNPs in open chromatin relative to the overall open fraction, with significance from 1,000 within-chromosome circular shifts of the open-chromatin labels, and the AUC for ranking open above closed variants. Overlapping CDS from alternative transcripts were merged before non-coding SNPs were defined, and the upstream compartment was the 1 kb before each annotated gene start. Alignment-based conservation served as a positive control. In rice and maize it was measured as GERP++ rejected substitutions, the number of substitutions expected under neutrality minus the number estimated at a site (72), so that positive values mark sites that changed less than expected across the aligned species; rice scores were the Ensembl Plants track for a whole-genome alignment of 11 *Oryza* genomes (IRGSP-1.0; 73) and maize scores those of Kistler et al. (74), whose coordinates we confirmed as B73 v4 (mean score 3.17 at coding SNPs against 1.16 at intragenic non-coding SNPs). In *Arabidopsis*, phyloP (75) was computed at each panel SNP from the 18-species Brassicales alignment (76) as processed for GPN-Star (45), with a neutral REV model fitted by phyloFit (PHAST; 77) to one million randomly drawn intergenic columns and the conservation–acceleration mode, so that positive values indicate slower-than-neutral substitution. In rice and maize, sites without alignment coverage have no score (GERP coded 0 or absent) and were excluded; in *Arabidopsis*, SNPs at which no other species aligned have phyloP 0 and were kept (results without them in Fig. S3c). In maize, where GERP covers few of the shared-sample SNPs, the same-SNP comparison used the 130,684 intragenic non-coding SNPs with GERP and with scores from all three models.

## Trait association

Association statistics came from GEMMA linear mixed models (v0.98.5; 78): five traits in rice, six in *Arabidopsis* and three in maize (Table S3). Each model used a centered relatedness matrix from the panel genotypes and an intercept as the only fixed covariate, and we report the Wald test (-gk 1; -lmm 4); SNPs were filtered at GEMMA’s defaults (MAF $\geq 0.01$, missingness $\leq 5\%$), except in rice (MAF $\geq 0.01$, missingness $\leq 10\%$ among the 222 accessions). Gene-level tests compared the mean score of each gene with its strongest association (maximum $-\log_{10} P$) by Spearman correlation (mean $|\rho|$ over traits), and by the odds ratio of a median split of the gene score and of the gene’s association rank averaged over traits. With 18,542–33,633 genes per species (Table S2A), a correlation of about 0.02 would be detected with 80% power at $\alpha = 0.05$ if genes were independent; LD between neighboring genes lowers the effective number, most in rice. Because the strongest association grows with the number of SNPs tested, we also computed a partial correlation: the ranks of the gene score and of the association statistic were each regressed on the ranks of log SNP count and log gene length, and the residuals were correlated. The variant-level test asked how often each model’s most-constrained 1% fell among the 1% of rice SNPs with the smallest *P*, stratified by allele frequency, LD score and region (Mantel–Haenszel), against 1,000 within-chromosome circular shifts. For the LD decomposition, hits were the AraGWAS Catalog’s permutation-significant associations (60) or, in our panels, the top 3.1% of SNPs by minimum *P* to match that rate, and logistic models of hit status on the standardized absolute score and an LD score (sum of $r^2 \geq 0.1$ within 100 kb; PLINK in our panels; 68) gave odds ratios per standard deviation, with 95% intervals from 1,000 resamples of 1-Mb blocks. We computed the combined GPN × LD score of ref. 13 as, for each SNP, the sum over its LD partners ($r^2 \geq 0.1$ within 100 kb) of $r^2$ times their absolute GPN score. For the catalog, we used all 510,594 catalog SNPs (510,590 scored by GPN) and computed $r^2$ from the genotype matrix on which the catalog's associations were run, the imputed matrix of the AraGWAS Catalog (2,029 accessions, no missing calls; 60). Ref. 13 used the same matrix and radius. Its released code keeps $r^2 \geq 0.1$, a threshold its text does not state, and multiplies the LD matrix by the vector of absolute GPN scores, which includes the SNP's own score. Including it here changed the odds ratio from 18.19 to 18.20. With $r^2$ from the 1001 Genomes call set instead (1,135 accessions, 16% of genotype calls missing; 507,445 of the catalog SNPs), the LD score alone gave 17.3, the combined score 21.6 and the GPN term 1.03. In the catalog, models other than GPN were tested on the 103,800 catalog SNPs present and scored in the 1001 Genomes panel (69,393 scored by GPN, PlantCaduceus and PlantCAD2; AgroNT, 31,323). In rice, the grass-trained GPN, scored on SNPs within gene models, gave a gLM term of 1.01 (95% interval 0.98–1.05); it was not run in the other panels and is not shown in Fig. 5d. With hits defined instead as SNPs significant at a 5% FDR in any trait (1,465 in rice, 51 in Arabidopsis and 45 in maize among the SNPs scored by GPN), the gLM term was 0.75–0.91 in rice, 0.96–1.07 in Arabidopsis and 0.81–1.11 in maize, and every 95% interval included 1. Intervals for GPN-Star came from 1,000 bootstrap resamples of 1-Mb gene blocks. At *Wx* (Fig. S8), we took the panel SNPs in chr6:1,720,000–1,860,000, their strongest association over the five texture traits and the genome-wide rank of the absolute

GPN and PlantCaduceus scores; glutinous accessions were those carrying the 23-bp duplication in exon 2 of *Wx* (80), identified in the read alignments.

As a control at the trait scale, alignment conservation was put through the same tests. Gene means of GERP (rice, maize) or phyloP (*Arabidopsis*) over a gene’s scored SNPs were correlated with each trait’s gene statistic as above, on the genes with a conservation score and with GPN and PlantCaduceus gene scores (11,412 in rice, 24,424 in *Arabidopsis*, 27,898 in maize). With correlations oriented so that positive values mean stronger association for more-constrained genes, the mean partial correlation over traits was 0.048, 0.031 and −0.057 for conservation, 0.018, 0.018 and 0.055 for GPN and 0.030, 0.010 and 0.048 for PlantCaduceus. In rice, on the 473,683 tested SNPs with a GERP score and scores from the three core models, the most-constrained 1% by GERP appeared 0.99 times as often as expected among the 1% most-associated SNPs (circular-shift $P = 0.57$), against 0.89, 1.05 and 0.92 for GPN, PlantCaduceus and AgroNT.

Association loci (Fig. 4b,c) were built from the SNPs significant at an FDR of 5% for any trait (51 in *Arabidopsis*, 1,465 in rice and 1,004 in maize, all for days to silk), each carrying its strongest $P$ over traits. PLINK clumping (68) with only these SNPs as index candidates ($r^2 \geq 0.1$; 250 kb in *Arabidopsis*, 1,000 kb in rice, 500 kb in maize) gave 9, 36 and 80 independent loci. Around each lead SNP we took the tested and scored SNPs within ±10 kb in *Arabidopsis* (about three times the LD half-decay distance), ±70 kb in rice (the window used at *Wx*) and ±180 kb in maize (about three times its LD half-decay distance of about 60 kb; Table S1) and recorded whether the SNP with the highest genome-wide GPN constraint rank was the lead SNP (expected by chance, the sum over loci of one over the number of SNPs), the within-locus percentile of that SNP’s strongest association and the within-locus percentile of the lead SNP’s constraint rank, each tested against 0.5 by a Wilcoxon signed-rank test over loci. With absolute instead of signed scores, as at *Wx*, GPN’s top SNP was again the lead at 0, 1 and 0 loci, and the percentiles stayed near 0.5 (0.42, 0.63 and 0.52 for association of the top SNP; 0.60, 0.58 and 0.57 for constraint of the lead; $P > 0.15$). Because maize GPN scores did not cover every panel SNP, the 216,287 maize window SNPs without one were scored with the same protocol (re-scoring 300 SNPs that already had scores reproduced them, $r > 0.9999$). With ±70 kb windows in maize, GPN’s top SNP was the lead at 0 of 80 loci (0.08 expected; medians 0.44 and 0.46). PlantCaduceus (*Arabidopsis* and rice) and AgroNT (rice; its *Arabidopsis* scores cover coding SNPs only) gave the same pattern: the top SNP was the lead at 0 of 9, 0 of 36 and 0 of 36 loci, with median within-locus association percentiles of 0.55, 0.45 and 0.40 and median constraint percentiles of the lead of 0.55, 0.56 and 0.54 (Wilcoxon $P \geq 0.15$). The gene-rank density maps (Fig. S9) used the gene-level scores and strongest associations of Fig. 4a, with the strongest association over traits re-ranked, binned in hexagonal cells.

## Genomic prediction

GBLUP used a VanRaden relationship matrix (81) in kernel ridge regression, with phenotypes centered on the training mean and the penalty chosen by inner cross-validation. Per-accession embeddings were the genotype-weighted sum of the SNPs’ reference-window hidden states, read at one layer per model, not selected on prediction accuracy (GPN layer 18 at the unmasked SNP position, the peak of the rice region probe; PlantCaduceus layer 31; AgroNT layer 22 at the SNP’s token), for 100,000 SNPs per species drawn at random (seed 42; from all panel SNPs in rice and *Arabidopsis*, from intragenic SNPs in maize) and shared by all models and by GBLUP; on this subset the species-mean accuracy of GBLUP and of the GPN embedding (uncentred states) was within 0.02 of its value on all SNPs (in maize, on 200,000 intragenic SNPs). PlantCaduceus states were computed in bfloat16 and AgroNT states in half precision (cosine similarity to full-precision states $\geq 0.9996$ on 256 test SNPs). Hidden states were centered per dimension over SNPs before projection, because AgroNT’s states are dominated by a constant offset per dimension that otherwise reduces every embedding column to an accession’s total count of the coded allele; results without centring are in Fig. S5c. Embeddings were fitted with random forests (100 trees, other settings at scikit-learn defaults; main analysis) and with ridge regression (penalty 1 on standardized features). Neither learner was tuned, whereas the GBLUP penalty was chosen by inner cross-validation. *Arabidopsis* phenotypes were rank-based inverse-normal transformed. Accuracy is the Pearson $r$ of pooled out-of-fold predictions under fivefold cross-validation, averaged over ten random splits in rice and maize and five in *Arabidopsis*. Control projections kept the genotypes but replaced the centered hidden states with one random vector per SNP (the random projection of Fig. 5a,b), with hidden states permuted across SNPs, or with one random vector per 512-bp bin. As a stricter secondary comparison, each embedding was compared trait by trait with the strongest of the three fitted with the same learner (Fig. S5); because that control is chosen per trait on the same splits, this comparison favors the controls. The *Arabidopsis* learning curve held out 200 accessions in each of ten random splits, trained on 100, 200, 350, 500 or 700 of the remaining accessions, and measured accuracy as r on the held-out accessions, using the four traits phenotyped at every training size. SNP heritability was estimated by restricted maximum likelihood (REML) on a VanRaden relationship matrix from the SNPs polymorphic among the phenotyped accessions (rice 1,217,262 and *Arabidopsis* 778,618 panel SNPs; maize 199,988 of a random sample of 200,000 intragenic SNPs), rescaled for inbreeding by its mean diagonal minus its mean.

## Clade comparison

The grass-trained and Brassicales-trained GPN scored the same gene-body SNPs with the same masked, strand-averaged protocol (rice, 221,733 SNPs within gene models, plus 3,990 SNPs in genes that became testable in the 222-accession scans, used for gene-level association; *Arabidopsis*, 526,918; maize, 2,223,981); rescoring a subset with the Brassicales model through the same pipeline reproduced the stored scores in each species (rice, 20,000 SNPs, maximum difference 0.001; *Arabidopsis* and maize, 300 SNPs, $r > 0.9999$). Coding constraint was the CDS share of each model’s most-constrained 1% relative to the CDS share of all gene-body SNPs, with a 95% interval for the difference between models from 1,000 paired resamples of 1-Mb blocks. Relative changes between the two models (Fig. 6a) used paired resamples of 1-Mb blocks of SNPs (coding enrichment) or of genes grouped by 1-Mb block ($|\rho|$), with $|\rho|$ controlled for SNPs per gene and gene length as in *Trait association*. The cross-species comparison (Fig. S6) measured, for each model, the intergenic share of the most-constrained 1% of non-coding SNPs scored by all three models (rice, all such SNPs; *Arabidopsis*, a random sample of 100,000 non-coding SNPs, 99,759 scored by all three) relative to all of those SNPs, with 95% intervals from 1,000 resamples of 1-Mb blocks.

## Rare variants

In *Arabidopsis*, biallelic SNPs from the full 1001 Genomes call set (1,135 accessions) were binned by MAF ($< 0.5\%$, 0.5–1%, 1–5%, $\geq 5\%$) and 40,000 were sampled per bin. In rice, SNPs were jointly called in 320 resequenced accessions (NCBI BioProject PRJNA1003283; 57) with bcftools (82), filtered for quality, mapping quality, depth (0.5–2 times the median), strand support and distance from indels (more than 5 bp), with heterozygous calls set to missing and a call rate of at least 90%; SNPs were binned by the number of accessions homozygous for the minor allele (2–3, 4–15, $\geq 16$) and 30,000 were sampled per bin. In maize, biallelic SNPs on chromosomes 1–10 of the MaizeGDB 2024 high-coverage call set (83; B73 v5; 84; 1,493 of its 1,498 accessions, excluding five HapMap3 teosinte and landrace accessions; heterozygous calls set to missing; call rate of at least 90%) were binned by MAF as in *Arabidopsis*, and 40,000 were sampled per bin. Each SNP was scored by the models as above, the most-constrained 1% was defined on the pooled set, and rare (lowest bin) and common (highest bin) SNPs were compared by odds ratio with 95% intervals from 1,000 resamples of 1-Mb blocks. In *Arabidopsis*, the same odds ratio was also computed among coding SNPs (CDS of the reference annotation), keeping the most-constrained 1% defined on the pooled set. For Fig. 6, the two bins below 1% were pooled in *Arabidopsis* and maize so that all three species share three frequency classes. Orientation was checked by scoring the minor rather than the non-reference allele and by using absolute scores. The *Arabidopsis* call set was not filtered for missing genotypes; among the 83,939 sampled SNPs with at most 10% missing calls the odds ratios were larger (GPN 4.54, PlantCaduceus 4.48, PlantCAD2 4.16, AgroNT 2.75 and the grass-trained GPN 1.56, against 2.74, 3.95, 3.03, 1.84 and 1.38).

# Supplementary Figure Legends

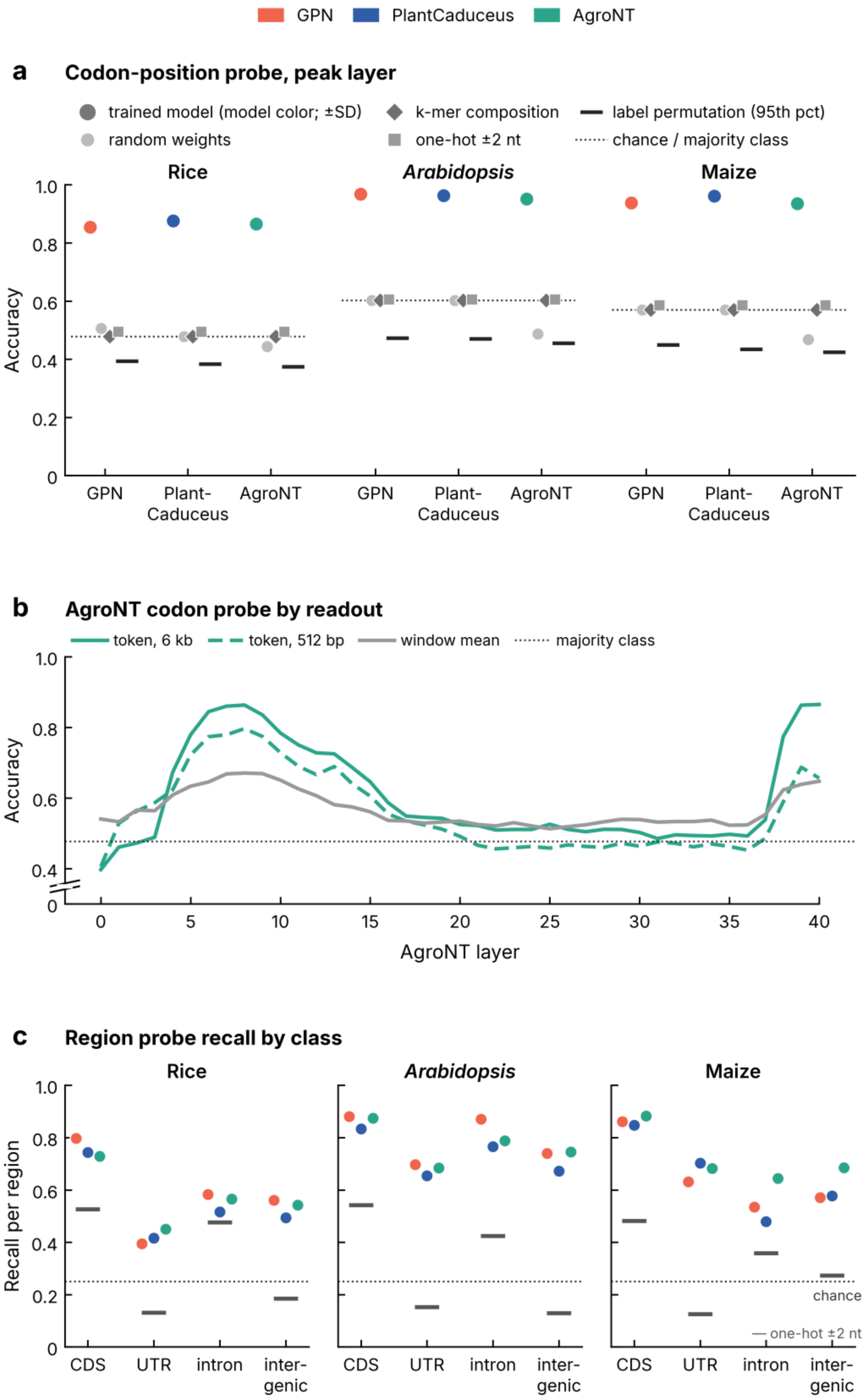

**Figure S1. Probe controls and AgroNT readout.** (a) Peak accuracy of the codon-position probe

(about 2,500 coding SNPs per species) in rice, *Arabidopsis* and maize, for each trained model (colored circles, ±SD across folds) and four controls: randomly initialized copies of the same architecture (light gray circles), k-mer composition of the model’s input window (dark gray diamonds), one-hot encoding of the five central bases (gray squares) and the 95th percentile of 100 label permutations (black bars); dotted line, majority class. Controls for the region probe are in Fig. 2b. Randomly initialized copies reached 0.30–0.38 for region and at most 0.03 above the majority rate for codon position; k-mer composition reached at most 0.55 for region and the majority rate for codon position. Region identity was partly recoverable from composition alone, most in rice, where the trained models led the best composition baseline by 0.03–0.07, against 0.10–0.25 in *Arabidopsis* and maize. Holding out 1-Mb blocks or whole chromosomes (rice) changed each peak by at most 0.013, and holding out 1-Mb blocks in *Arabidopsis* and maize by at most 0.008. (b) AgroNT codon-position accuracy in rice by layer, read at the SNP token with a 5,994-bp (6 kb) or 512-bp input, or averaged over the 5,994-bp window (0.67 at the peak, so the signal is local and pooling dilutes it); dotted, majority class. (c) Recall of the region probe for each class in rice, *Arabidopsis* and maize; bars, one-hot encoding of the five central bases; dotted, chance.

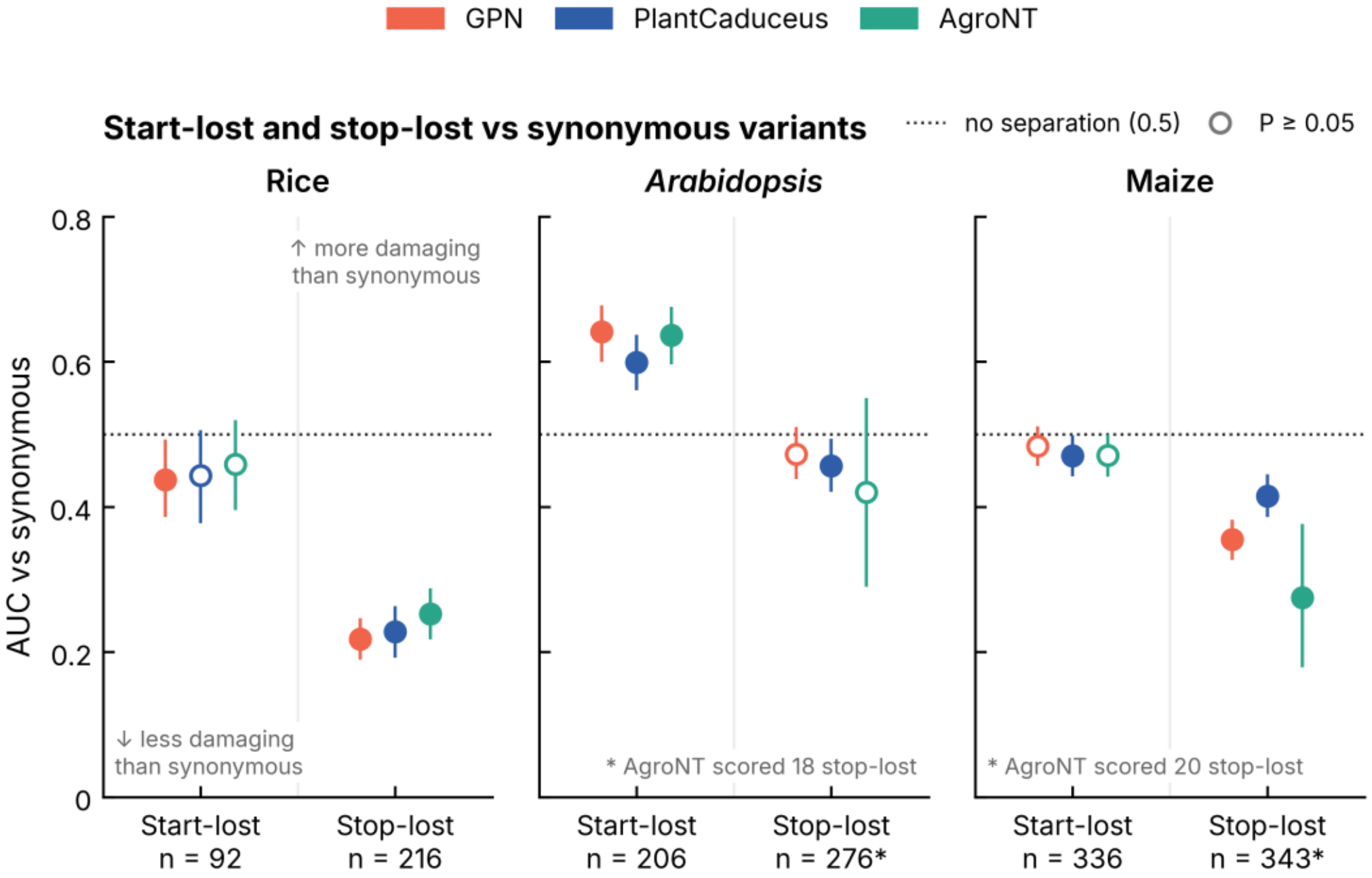

**Figure S2. Start-lost and stop-lost variants.** Start-lost variants were separated only in *Arabidopsis* (AUC 0.60–0.64; 0.44–0.48 in rice and maize), and stop-lost variants were scored as less damaging than synonymous ones in rice and maize (AUC 0.22–0.42) and, weakly, by PlantCaduceus in *Arabidopsis* (0.46). AUC for separating start-lost (SNPs in an ATG start codon) and stop-lost variants from synonymous variants in each species (bars, 95% intervals from 1-Mb block resampling); dotted, no separation (0.5), with values above it meaning the class is scored as more damaging than synonymous variants; open symbol, $P \geq 0.05$ (block bootstrap); n, variants per class; asterisk, AgroNT scored fewer stop-lost variants (18 in *Arabidopsis*, 20 in maize).

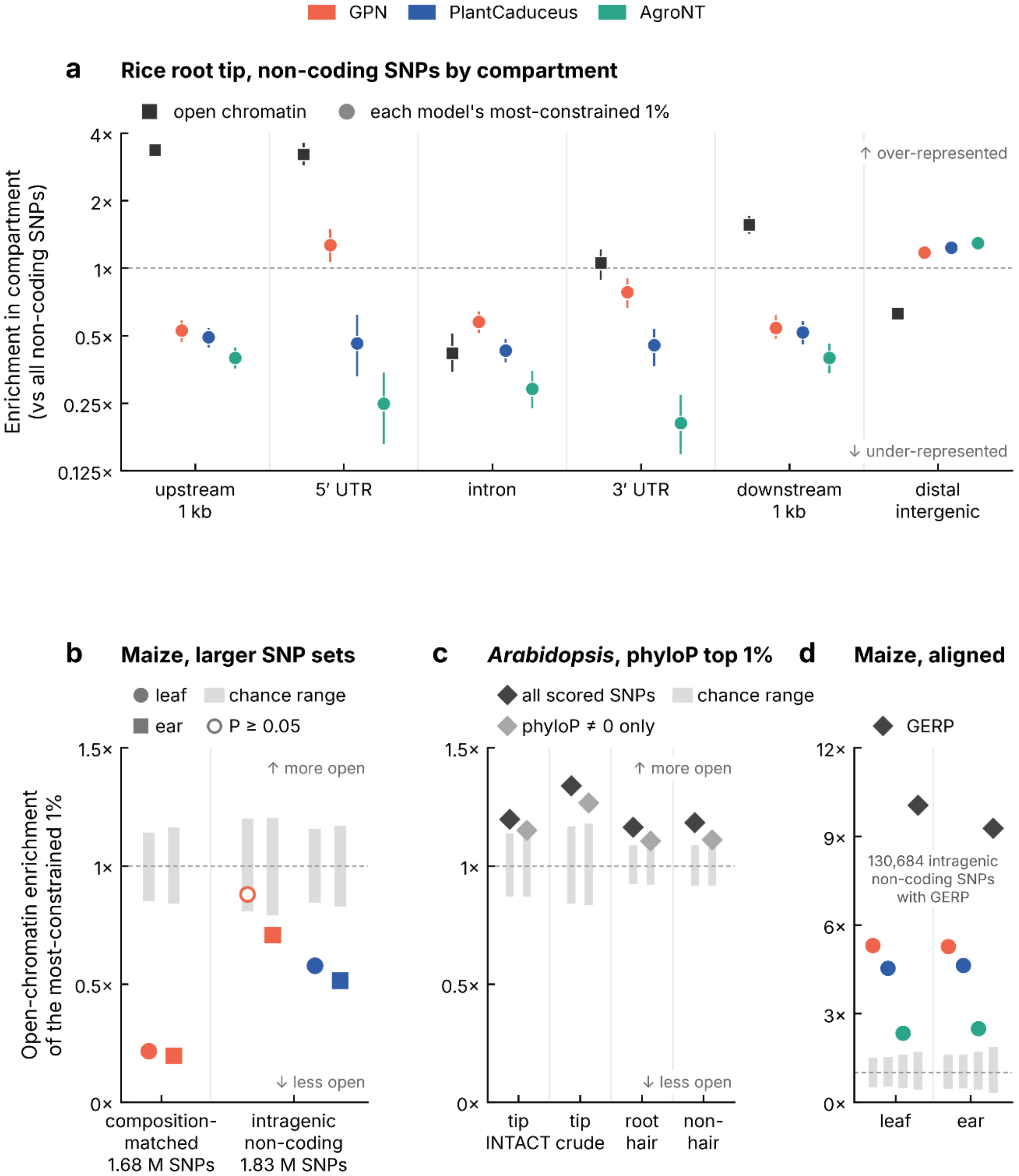

**Figure S3. Chromatin details.** (a) Rice root tip: enrichment of open-chromatin SNPs (black squares) and of each model’s most-constrained 1% (colored circles) in each compartment, relative to all non-coding SNPs (log scale; bars, 95% intervals from 1-Mb block resampling); open chromatin was 3.4-fold enriched upstream of genes, and each model’s most-constrained 1% 0.40- to 0.53-fold. (b) Maize leaf (circles) and ear (squares): open-chromatin enrichment of the most-constrained 1% of GPN on the full composition-matched set from which the Fig. 3c sample was drawn (1.68 million SNPs), and of GPN and PlantCaduceus on intragenic non-coding SNPs (1.83 million). (c) *Arabidopsis* root: open-chromatin enrichment of the phyloP top 1% among phyloP-scored non-coding SNPs, all positions (dark) or nonzero phyloP only (light); Fig. 3c uses the 100,000-SNP sample shared with the gLMs. (d) Maize leaf and ear, the 130,684 intragenic non-coding SNPs with GERP (74): open-chromatin enrichment of the most-constrained 1% of each model (circles) and of GERP (diamonds) on these same SNPs, the 7% of intragenic non-coding SNPs aligned across angiosperms (GERP 9.3- to 10.1-fold; GPN 5.3-fold; PlantCaduceus 4.5- to 4.6-fold; AgroNT 2.3- to 2.5-fold; $P \leq 0.02$). Non-coding exonic SNPs form a fifth of this set and are 11 to 13 times as often open as intronic ones. Across all 1.83 million intragenic non-coding SNPs (b), GPN and PlantCaduceus remained depleted (0.51- to 0.88-fold; significant in three of four), and in rice, where all scores were compared on SNPs with GERP scores, no model was significantly enriched (Fig. 3c). In b–d, gray bars, 95% range of within-chromosome circular shifts (chance); open symbol, $P \geq 0.05$; dashed, 1×.

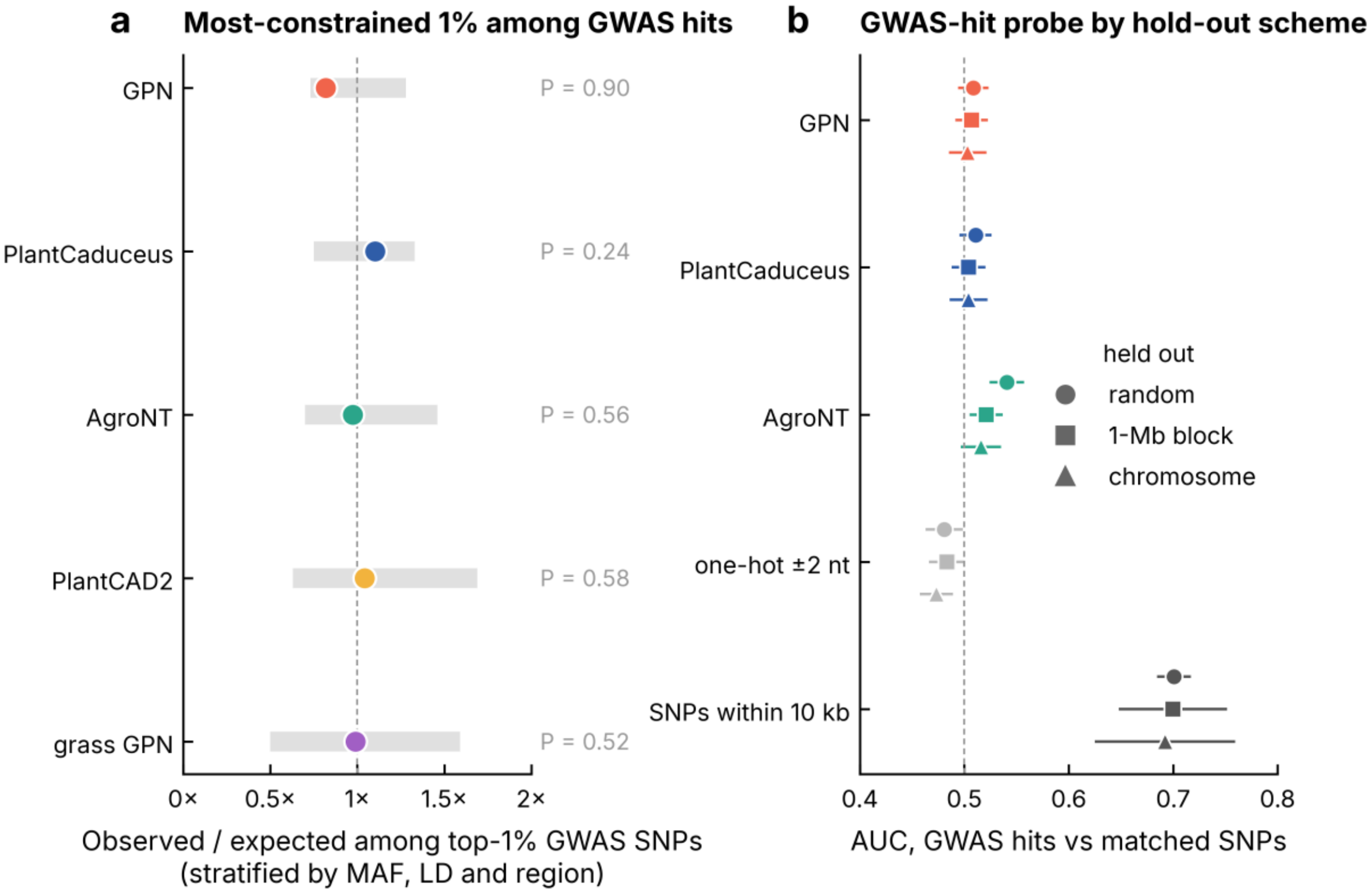

**Figure S4. Variant-level enrichment and the GWAS probe.** (a) Observed over expected count of each model’s most-constrained 1% among the 1% of rice SNPs most associated with any trait, stratified by allele frequency, LD and region; gray, 95% range of 1,000 circular shifts; numbers, one-sided $P$ for enrichment. PlantCAD2 and the grass-trained GPN cover SNPs within gene models only. (b) AUC of hidden-state probes separating 1,064 GWAS-associated from 8,000 region-matched rice SNPs, averaged over layers (±SD across folds), holding out random SNPs, 1-Mb blocks or chromosomes, against a one-hot encoding of the five central bases and a count of SNPs within 10 kb; with random-SNP and chromosome hold-outs the probes reached mean AUCs of 0.51–0.54 and 0.50–0.52, against 0.70 and 0.69 for the count of nearby SNPs.

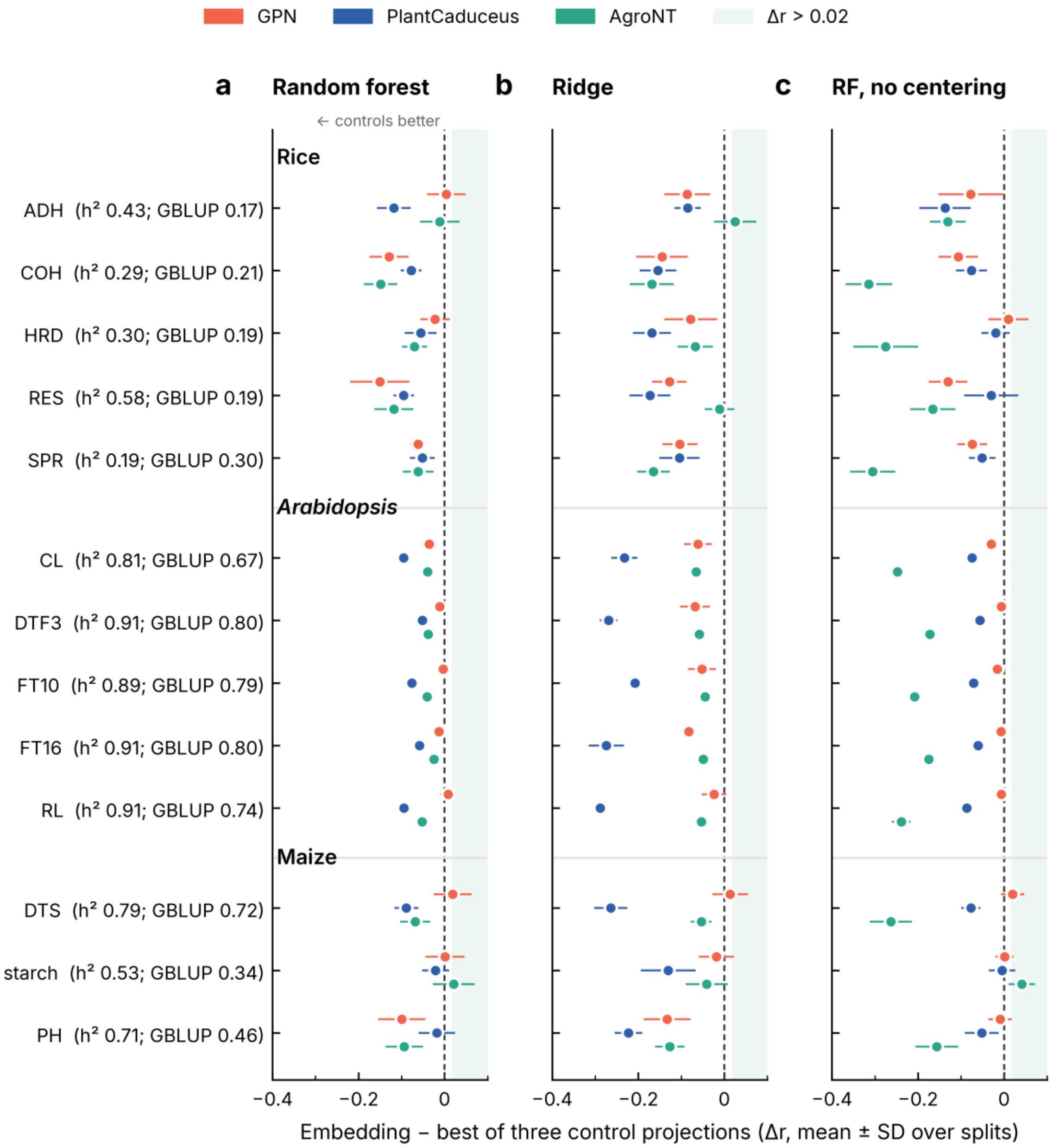

**Figure S5. Genomic prediction by trait.** Embedding minus the strongest of three control projections fitted with the same learner ($\Delta r$, mean ± SD over splits) for GPN, PlantCaduceus and AgroNT on 100,000 shared SNPs per species: (a) random forests on centered hidden states (main analysis); (b) ridge regression on centered hidden states; (c) random forests on uncentred hidden states. Shading marks $\Delta r > 0.02$; the three control projections keep the genotypes and replace the hidden states (one random vector per SNP, hidden states permuted across SNPs, or one random vector per 512-bp bin), and the best of them is taken per trait. SNP heritability ($h^2$, REML) and GBLUP accuracy beside each trait. The embeddings were 0.16–0.19 below GBLUP on average over traits in *Arabidopsis* and 0.13–0.15 in maize; in rice their accuracy was r 0.20–0.23, against 0.26–0.27 for a random projection ($h^2$ 0.19–0.58 in rice, 0.81–0.91 in *Arabidopsis*, 0.53–0.79 in maize). Against a random projection fitted the same way (Fig. 5a), the embedding fell short on average for eight of nine model–species pairs (by 0.003–0.067; maize GPN +0.027), and none of the five combinations more than 0.02 above it approached GBLUP outside rice; against the strongest control (a) it exceeded by more than 0.02 only for AgroNT, maize starch content (+0.022); with ridge regression (b) it fell short on average for every model and species (by 0.05–0.25; one of 39 above 0.02). In the *Arabidopsis* learning curve (Fig. 5b), gains generally shrank as training size grew; trait abbreviations as in Table S3 (maize: DTS, days to silk; PH, plant height).

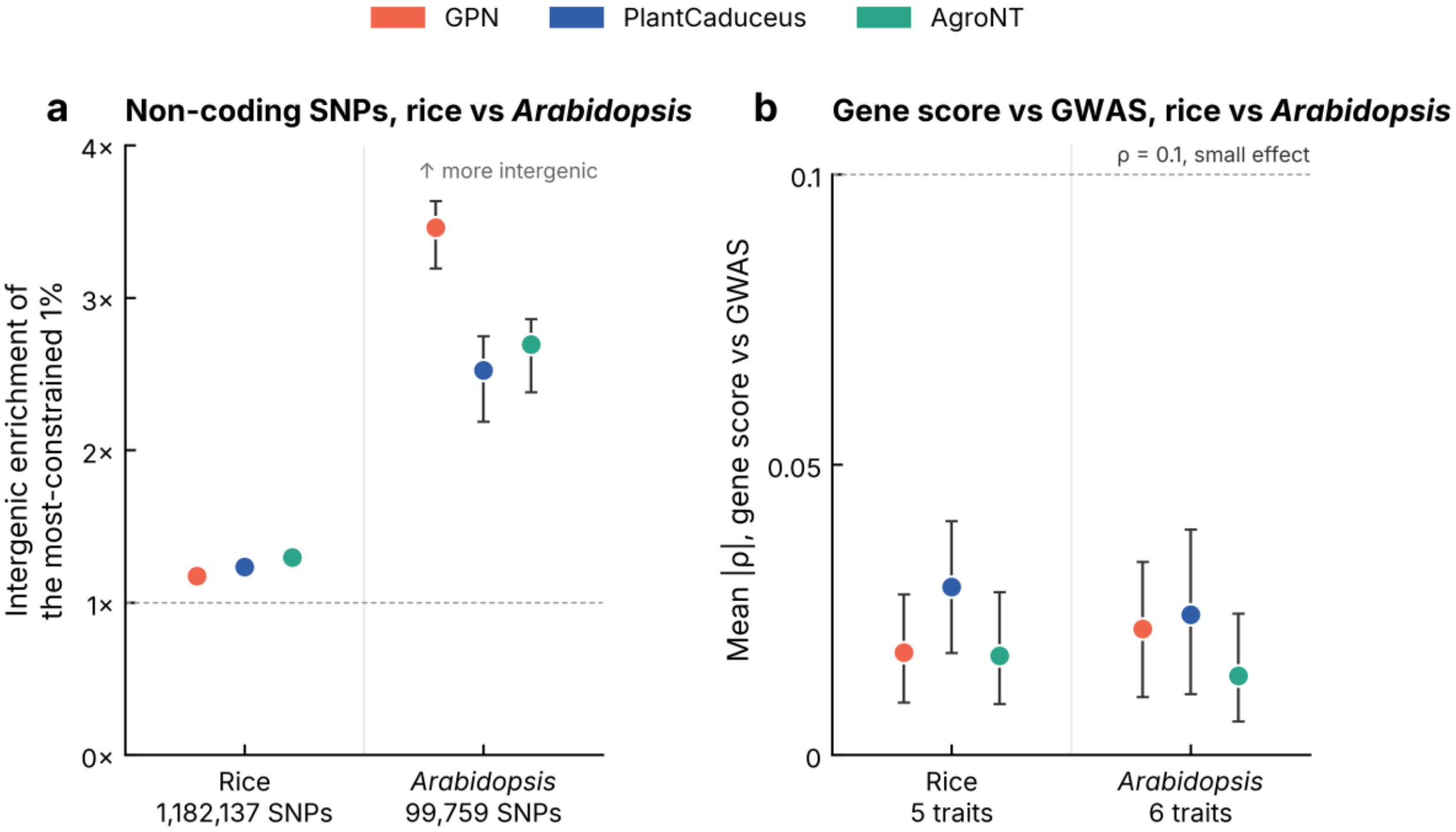

**Figure S6. Constraint and trait association across species.** (a) Intergenic share of each model’s most-constrained 1% of non-coding SNPs relative to all non-coding SNPs scored by all three models, in rice (all such SNPs) and *Arabidopsis* (a random sample of 100,000 non-coding SNPs, 99,759 scored by all three models). (b) Mean absolute Spearman correlation between gene-level scores and GWAS statistics (rice, 5 traits; *Arabidopsis*, 6); dashed, $|\rho| = 0.1$. Bars, 95% intervals from 1,000 resamples of 1-Mb blocks. The rise in (a) is shared by all three models and therefore reflects the species rather than training clade. Maize is not shown: 89% of its non-coding panel SNPs are intergenic, so the ratio in (a) cannot exceed 1.12; its gene-level correlations are in Fig. 4a and Table S2A.

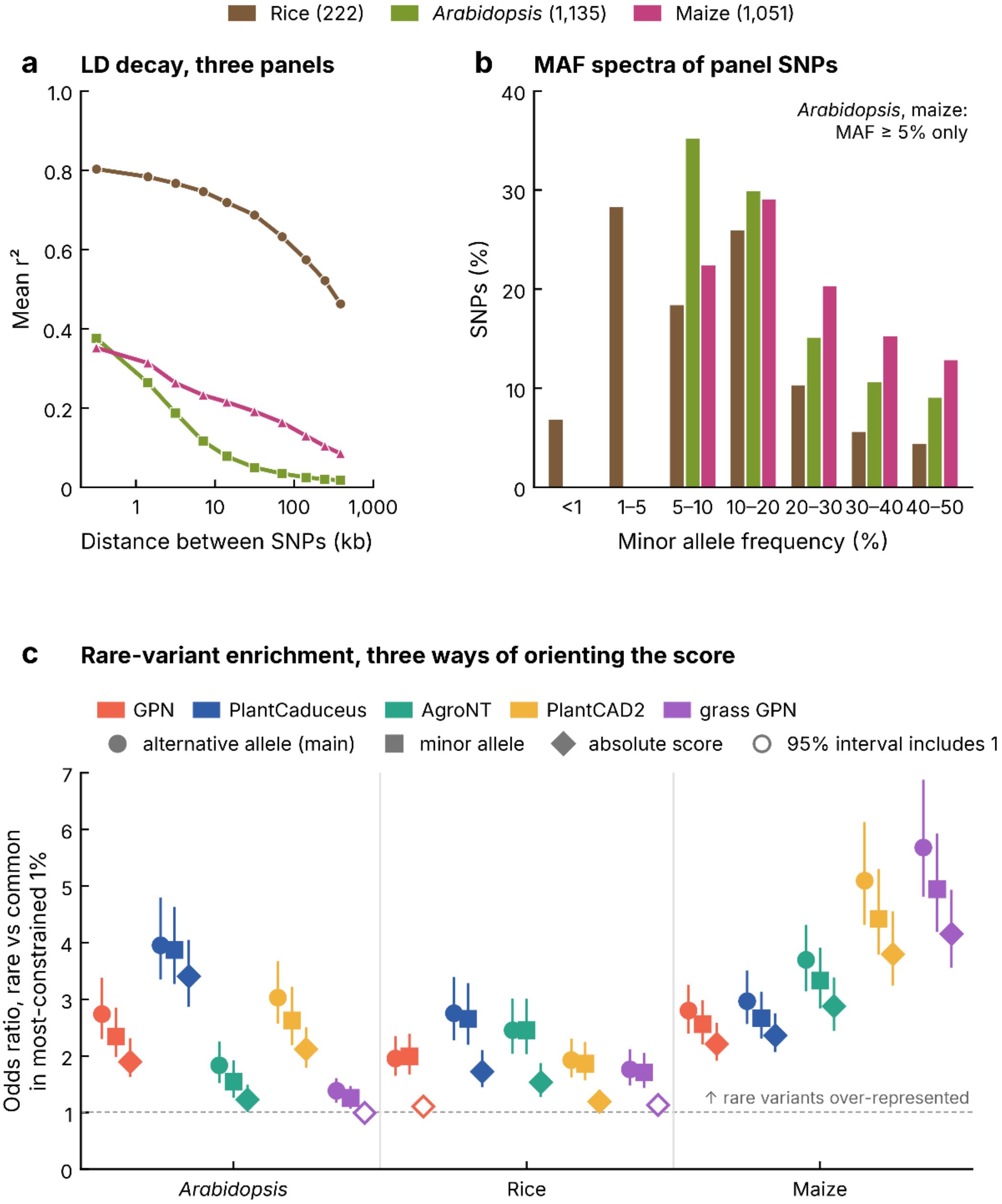

**Figure S7. Panel structure and the orientation of rare-variant enrichment.** (a) Mean $r^2$ by distance in the three association panels (accessions in parentheses; species colors are distinct from the model colors used in c). (b) Minor-allele-frequency spectra of the panel SNPs in the genotyped accessions (rice, the 222 phenotyped accessions); the *Arabidopsis* and maize panels contain only SNPs with MAF ≥ 5%, and rice is shown before the association filter of MAF ≥ 0.01. (c) Odds ratio (95% interval, 1-Mb block resampling) for rare (MAF < 0.5% in Arabidopsis and maize; rice, 2–3 of 320 accessions homozygous for the minor allele, about 0.6–0.9%) versus common (MAF ≥ 5%; rice, ≥ 16 of 320) SNPs in each model’s most-constrained 1% (five models in each species), scoring the alternative allele (main analysis), the minor allele, or the absolute score; open symbol, interval includes 1; dashed, 1. Lower 95% bounds for the main analysis were 1.18–3.35 in *Arabidopsis*, 1.48–2.28 in rice and 2.40–4.81 in maize; among coding SNPs in *Arabidopsis* the odds ratio was larger for GPN, PlantCaduceus and PlantCAD2 (5.2–6.0; point estimates). Scoring the minor allele gave 1.26–3.87 in *Arabidopsis*, 1.71–2.66 in rice and 2.56–4.95 in maize. With absolute scores the enrichment

held for four of the five models in *Arabidopsis* (1.23–3.41; lower bound 1.01 for AgroNT; not for the grass-trained GPN, odds ratio 0.99), for all five in maize (2.21–4.16; lower bounds 1.91–3.56), and in rice for PlantCaduceus, AgroNT and PlantCAD2 (lower bound 1.00 for PlantCAD2) but not for the two GPN models.

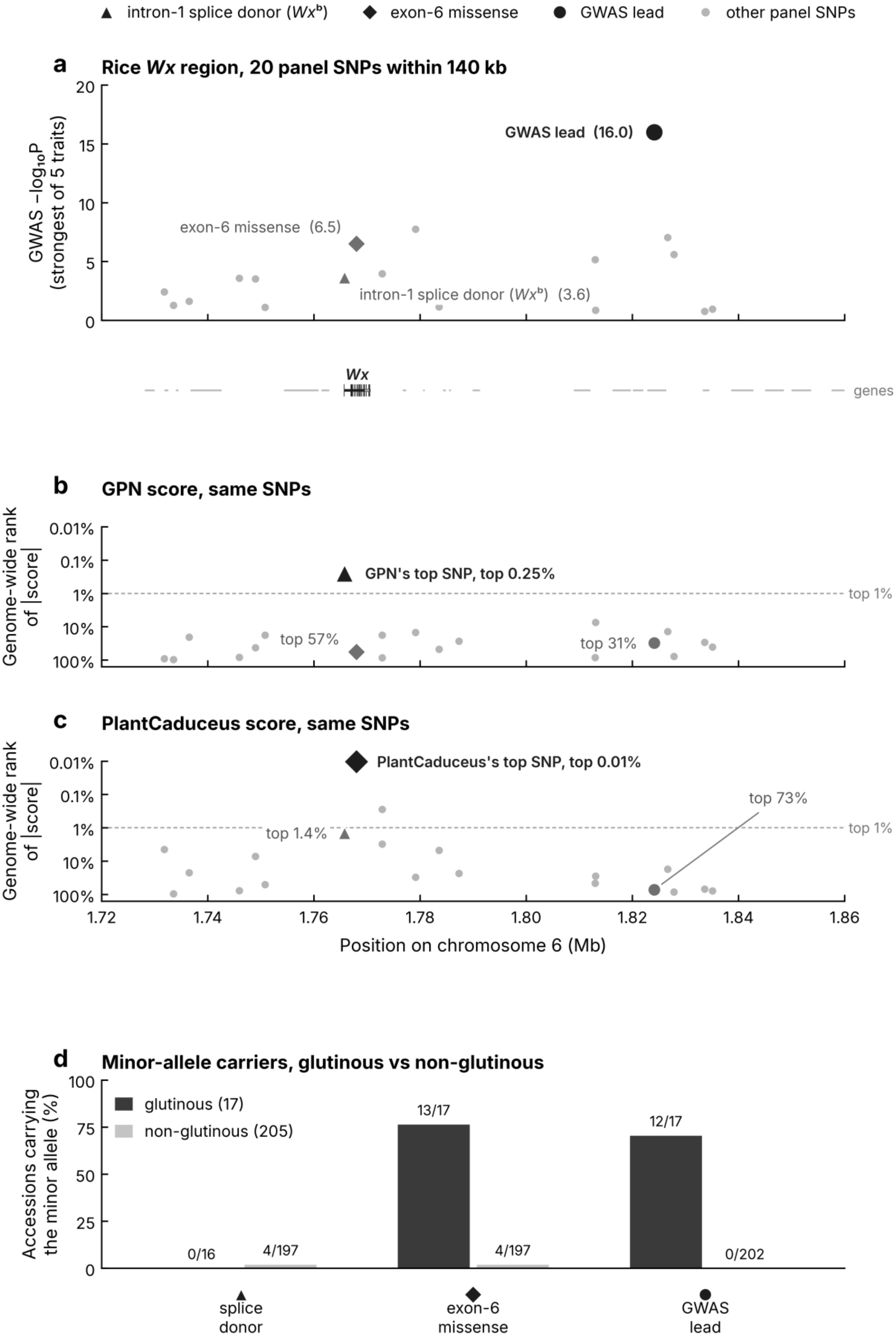

intron-1 splice donor ($Wx^b$)
exon-6 missense
GWAS lead
other panel SNPs
a
Rice Wx region, 20 panel SNPs within 140 kb
GWAS $-\log_{10}P$ (strongest of 5 traits)
20
15
10
5
0
GWAS lead (16.0)
exon-6 missense (6.5)
intron-1 splice donor ($Wx^b$) (3.6)
Wx
genes
b
GPN score, same SNPs
Genome-wide rank of |score|
0.01%
0.1%
1%
10%
100%
GPN's top SNP, top 0.25%
top 1%
top 57%
top 31%
c
PlantCaduceus score, same SNPs
Genome-wide rank of |score|
0.01%
0.1%
1%
10%
100%
PlantCaduceus's top SNP, top 0.01%
top 73%
top 1%
top 1.4%
1.72
1.74
1.76
1.78
1.80
1.82
1.84
1.86
Position on chromosome 6 (Mb)
d
Minor-allele carriers, glutinous vs non-glutinous
Accessions carrying the minor allele (%)
100
75
50
25
0
glutinous (17)
non-glutinous (205)
0/16
4/197
13/17
4/197
12/17
0/202
splice donor
exon-6 missense
GWAS lead

**Figure S8. Rice *Wx*: molecular severity and association.** (a) Strongest association with any of the five texture traits for the 19 of the 20 panel SNPs in the 140-kb window chr6:1,720,000–1,860,000 around *Wx* that passed the association filter (gene models below; *Wx* in black). (b, c) Genome-wide rank of absolute GPN (b) and PlantCaduceus (c) scores for the same SNPs (log scale); dashed, top 1%. Marked SNPs (exon and intron numbers of transcript Os06t0133000-01): triangle, intron-1 splice donor ($Wx^b$; chr6:1,765,761); diamond, exon-6 missense (chr6:1,768,006); circle, GWAS lead (chr6:1,824,110), 56–58 kb from the other two. In a–c the marked SNP ranked first in the panel is black and named (the GWAS lead, GPN’s top SNP and PlantCaduceus’s top SNP); the other two are gray. Absolute scores are used because the reference carries $Wx^b$. (d) Share of the 17 glutinous and 205 non-glutinous accessions carrying the minor allele of each marked SNP (numbers, carriers over genotyped accessions). The splice donor was carried by four accessions, none of them glutinous, and was weakly associated ($-\log_{10} P$ 3.6), whereas the lead SNP ($-\log_{10} P$ 16.0) marked the glutinous accessions (12 of 17 carried its minor allele, no non-glutinous accession did). In the panel, minor-allele frequencies are 0.02 (splice donor), 0.08 (missense) and 0.05 (lead SNP); $r^2$ between the lead SNP and the missense variant is 0.72, and between the lead SNP and the splice donor 0.001.

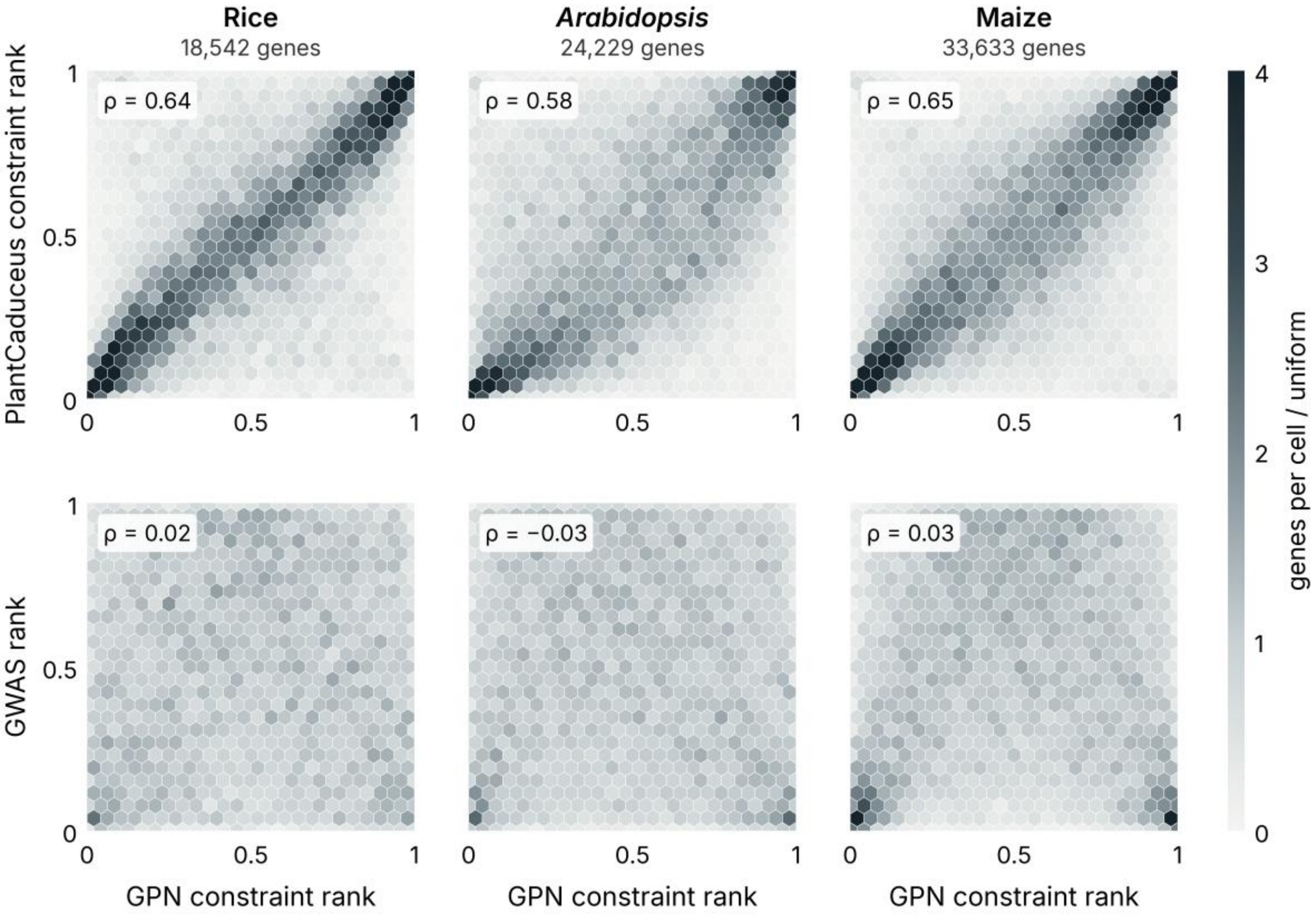

**Figure S9. Gene rankings by two gLMs agree with each other but not with association.** Density of genes by GPN constraint rank (rank of the negative gene mean score) against PlantCaduceus constraint rank (top) and against GWAS rank (strongest association over the traits of each species, re-ranked; bottom) in rice (18,542 genes), *Arabidopsis* (24,229) and maize (33,633); color, genes per hexagonal cell relative to a uniform distribution; numbers, Spearman $\rho$. The *Arabidopsis* maps use the genes with association statistics for all six traits (Table S2A gives the largest number over traits). Association ranks are not controlled for SNPs per gene or gene length (partial correlations in Fig. 4a). AgroNT’s constraint ranks correlated with GPN’s at $\rho = 0.27–0.62$ and, like those of PlantCaduceus, were as weakly related to GWAS rank ($|\rho| = 0.02–0.06$).

# Supplementary Tables

**Table S1. Association panels.**

| | Rice | *Arabidopsis* | Maize |
|---|---|---|---|
| Population | temperate *japonica*, mostly Korean | 1001 Genomes | WiDiv inbred lines |
| Mating system | selfing crop | selfing wild species | outcrossing crop (inbred lines) |
| Accessions, genotyped / analyzed | 227 / 222 | 1,135 / 850–1,003 | 1,051 / 229–236 |
| SNPs (MAF filter) | 1,254,682 (≥ 0.05 in the 291 accessions of the source set; association ≥ 0.01 in 222) | 778,619 (≥ 0.05) | 17,653,087 (≥ 0.05); 2,223,981 intragenic scored by all models (AgroNT, 2,218,598; Table S4) |
| LD half-decay distance | > 500 kb | ~3–4 kb | ~60 kb |
| Traits (genomic prediction) | 5 cooked-rice texture (5) | 6 (5) | 3 (3) |
| SNP heritability (REML), range | 0.19–0.58 | 0.81–0.91 | 0.53–0.79 |
| Inside GPN training clade | no | yes | no |

**Table S2. Trait association by model.** (A) Gene level: Spearman correlation between each gene’s mean score and its strongest association (smallest $P$ among its SNPs), raw and partial (ranks of score and GWAS statistic residualized on ranks of log SNP count and log gene length), summarized as the mean and maximum $|\rho|$ over traits (genes, the largest number over traits; gene means use the SNPs each model scored, Table S4 Note 4, so *Arabidopsis* AgroNT gene means rest on coding SNPs); odds ratio when genes are split at the median of score and of mean GWAS rank. Partial $\rho$ was negative in all but four cells, all in *Arabidopsis*: PlantCaduceus for one trait and the grass-trained GPN, out of clade there, for three. (B) Rice, variant level: count of each model’s most-constrained 1% among the 1% of SNPs most associated with any trait, observed against expected after stratifying by allele frequency, LD and region; 95% null range and one-sided $P$ from 1,000 within-chromosome circular shifts. PlantCAD2 and the grass-trained GPN were scored on SNPs within gene models only (225,723, of which 198,292 were tested for association).

| Species | Model | Genes | Traits | Mean $\lvert\rho\rvert$ | Max $\lvert\rho\rvert$ | Mean $\lvert$partial $\rho\rvert$ | Max $\lvert$partial $\rho\rvert$ | Median-split OR |
| --- | --- | --- | --- | --- | --- | --- | --- | --- |
| Rice | GPN | 18,542 | 5 | 0.018 | 0.024 | 0.012 | 0.017 | 1.09 |
| Rice | PlantCaduceus | 18,542 | 5 | 0.029 | 0.037 | 0.022 | 0.031 | 1.16 |
| Rice | AgroNT | 18,541 | 5 | 0.017 | 0.030 | 0.012 | 0.025 | 1.12 |
| Rice | PlantCAD2 | 18,542 | 5 | 0.024 | 0.033 | 0.019 | 0.028 | 1.10 |
| Rice | grass GPN | 18,542 | 5 | 0.015 | 0.020 | 0.010 | 0.015 | 1.07 |
| *Arabidopsis* | GPN | 24,436 | 6 | 0.022 | 0.029 | 0.017 | 0.023 | 0.90 |
| *Arabidopsis* | PlantCaduceus | 24,436 | 6 | 0.024 | 0.040 | 0.013 | 0.020 | 0.90 |
| *Arabidopsis* | AgroNT | 23,157 | 6 | 0.014 | 0.020 | 0.009 | 0.016 | 0.95 |
| *Arabidopsis* | PlantCAD2 | 24,436 | 6 | 0.019 | 0.024 | 0.019 | 0.024 | 0.90 |
| *Arabidopsis* | grass GPN | 24,436 | 6 | 0.014 | 0.019 | 0.003 | 0.006 | 0.95 |
| Maize | GPN | 33,633 | 3 | 0.035 | 0.039 | 0.055 | 0.058 | 1.12 |
| Maize | PlantCaduceus | 33,633 | 3 | 0.064 | 0.067 | 0.049 | 0.051 | 1.26 |
| Maize | AgroNT | 33,629 | 3 | 0.059 | 0.064 | 0.037 | 0.042 | 1.22 |
| Maize | PlantCAD2 | 33,633 | 3 | 0.061 | 0.066 | 0.053 | 0.057 | 1.26 |
| Maize | grass GPN | 33,633 | 3 | 0.066 | 0.073 | 0.073 | 0.080 | 1.20 |

| Species | Model | Genes | Traits | Mean $|\rho|$ | Max $|\rho|$ | Mean $|\text{partial } \rho|$ | Max $|\text{partial } \rho|$ | Median-split OR |
|---|---|---|---|---|---|---|---|---|

| Model | SNPs scored | Top-1% GWAS SNPs | Observed | Expected | Observed / expected | 95% null range | *P* (enrichment) |
|---|---|---|---|---|---|---|---|
| GPN | 991,252 | 9,913 | 81 | 98.9 | 0.82 | 0.73–1.28 | 0.90 |
| PlantCaduceus | 991,252 | 9,913 | 116 | 105.3 | 1.10 | 0.75–1.33 | 0.24 |
| AgroNT | 989,450 | 9,894 | 99 | 101.7 | 0.97 | 0.70–1.46 | 0.56 |
| PlantCAD2 | 198,292 | 1,873 | 23 | 22.1 | 1.04 | 0.63–1.69 | 0.58 |
| grass GPN | 198,292 | 1,873 | 22 | 22.3 | 0.99 | 0.50–1.59 | 0.52 |

**Table S3. Traits.** Association scans (GEMMA) and genomic prediction used the traits below. $h^2$, SNP heritability (± SE) from the null linear mixed model of the association scan (GEMMA) and from REML on panel SNPs (maize, a sample of intragenic SNPs; Methods); GBLUP, mean prediction accuracy (r) over the same random splits and 100,000 SNPs as Fig. 5a; –, trait not used for prediction. *Arabidopsis* phenotypes are accession-level values from AraPheno (one value per accession); rice traits are cooked-rice texture measurements (Methods); maize phenotypes are environment means from the Panzea trait matrix (Methods). Association SNPs are those GEMMA retained after its missingness and allele-frequency filters (defaults; rice, MAF ≥ 0.01 and missingness ≤ 10%).

| Species | Trait | Description | Accessions (association) | SNPs tested | $h^2$ (association) | Accessions (prediction) | $h^2$ (prediction) | GBLUP r |
|---|---|---|---|---|---|---|---|---|
| Rice | HRD | hardness | 222 | 991,252 | 0.29 ± 0.13 | 222 | 0.30 ± 0.13 | 0.19 |
| Rice | ADH | adhesiveness | 222 | 991,252 | 0.42 ± 0.15 | 222 | 0.43 ± 0.15 | 0.17 |
| Rice | COH | cohesiveness | 222 | 991,252 | 0.28 ± 0.12 | 222 | 0.29 ± 0.12 | 0.21 |
| Rice | RES | resilience | 222 | 991,252 | 0.58 ± 0.14 | 222 | 0.58 ± 0.14 | 0.19 |
| Rice | SPR | springiness | 222 | 991,252 | 0.18 ± 0.09 | 222 | 0.19 ± 0.10 | 0.30 |
| *Arabidopsis* | FT10 | flowering time, 10 °C (days) (AraPheno 261) | 1,003 | 410,376 | 0.87 ± 0.02 | 1,003 | 0.89 ± 0.02 | 0.79 |
| *Arabidopsis* | FT16 | flowering time, 16 °C (days) (AraPheno 262) | 970 | 400,784 | 0.88 ± 0.02 | 970 | 0.91 ± 0.02 | 0.80 |
| *Arabidopsis* | DTF1 | days to visible flower buds (AraPheno 703) | 936 | 394,537 | 0.91 ± 0.02 | – | – | – |

| Species | Trait | Description | Accessions (association) | SNPs tested | $h^2$ (association) | Accessions (prediction) | $h^2$ (prediction) | GBLUP r |
| --- | --- | --- | --- | --- | --- | --- | --- | --- |
| *Arabidopsis* | DTF3 | days to first open flower (AraPheno 702) | 923 | 397,674 | 0.88 ± 0.02 | 923 | 0.91 ± 0.02 | 0.80 |
| *Arabidopsis* | CL | cauline leaf number (AraPheno 705) | 904 | 394,634 | 0.78 ± 0.04 | 904 | 0.81 ± 0.04 | 0.67 |
| *Arabidopsis* | RL | rosette leaf number (AraPheno 704) | 850 | 387,169 | 0.88 ± 0.03 | 850 | 0.91 ± 0.03 | 0.74 |
| Maize | DTS | days to silk | 236 | 17,645,285 | 0.85 ± 0.06 | 236 | 0.79 ± 0.06 | 0.72 |
| Maize | PH | plant height | 236 | 17,645,285 | 0.71 ± 0.10 | 236 | 0.71 ± 0.09 | 0.46 |
| Maize | starch | starch content (NIR) | 229 | 17,644,635 | 0.52 ± 0.13 | 229 | 0.53 ± 0.12 | 0.34 |

**Table S4. Models, scoring conventions and exceptions.** Architecture fields are from each checkpoint’s configuration; parameter counts were recomputed from the released checkpoints, counting tied weights once; scoring fields are from the scripts that produced the scores. Variant effects are $\log P(\text{alt}) - \log P(\text{ref})$ at the readout position.

| Model | Checkpoint | Architecture | Depth × width | Parameters | Scoring window | Readout position | Variant masked | Strand handling |
| --- | --- | --- | --- | --- | --- | --- | --- | --- |
| GPN | songlab/gpn-brassicales | dilated convolutional | 25 × 512 | 65.9 M | 512 bp | central position | yes | forward and reverse complement, averaged |
| GPN (grass) | nberkowitz/gpn_grass | dilated convolutional | 25 × 512 | 93.1 M | 512 bp | central position | yes | forward and reverse complement, averaged |
| PlantCaduceus | kuleshov-group/PlantCaduceus_l32 | BiMamba (Caduceus) | 32 × 1024 | 225.4 M | 512 bp | central position (Note 2) | yes | forward and reverse complement, averaged (equal to a single pass; Note 2) |
| PlantCAD2 | kuleshov-group/PlantCAD2-Small-l24-d0768 | Caduceus (Mamba2 blocks) | 24 × 768 | 88.2 M | 512 bp | central position | yes | single pass (reverse-complement equivariant) |
| AgroNT | InstaDeepAI/agro-nucleotide- | transformer, 6-mer tokens | 40 × 1500 | 991.3 M | 3,000 bp (scores); 5,994 bp | 6-mer token containing the variant | yes | forward strand |

| Model | Checkpoint | Architecture | Depth × width | Parameters | Scoring window | Readout position | Variant masked | Strand handling |
|---|---|---|---|---|---|---|---|---|
| | transformer-1b | | | | (hidden states) | | | |

Note 1. All AgroNT scores use the masked protocol. In maize, gene-body scores (2,218,598 of 2,223,981 SNPs) combine coding SNPs, the 100,000-SNP gene-body sample and the remaining SNPs, scored with the same masked protocol and 3,000-bp window. An earlier unmasked maize array gave positive partial correlations with GWAS statistics (0.020 to 0.029); the masked array gives −0.030 to −0.042, like the other models.

Note 2. Readout position. GPN, the grass-trained GPN, PlantCaduceus and PlantCAD2 were read at 0-based position 256 of the 512-bp window (the GPN convention); the PlantCaduceus authors’ script reads position 255. Because the model is reverse-complement equivariant, our score is the authors’ score applied to the reverse strand, and the two positions agreed on 300 stored SNPs per species ($r \geq 0.9998$; largest difference 0.28 in log-likelihood units); averaging the forward and reverse-complement passes reproduced single-pass scores (difference below 0.001).

Note 3. The Brassicales- and grass-trained GPNs scored the same gene-body SNPs with the same masked, strand-averaged protocol and 512-bp window (Methods, Clade comparison).

Note 4. SNPs scored. GPN and PlantCaduceus scored every panel SNP in rice, all but one in Arabidopsis and every intragenic SNP in maize, and GPN also 1.5 million maize intergenic SNPs. AgroNT scored 1,252,476 of the 1,254,682 rice panel SNPs, 2,218,598 of the 2,223,981 maize intragenic SNPs (Note 1) and, in Arabidopsis, 246,698 SNPs (the coding SNPs and SNPs within 2 bp of a coding segment, among them 365 of the 538 canonical splice-site SNPs of Fig. 3a). PlantCAD2 and the grass-trained GPN scored SNPs within gene models in rice (225,723 SNPs), gene-body SNPs in Arabidopsis (519,546 and 526,918) and every maize intragenic SNP. The samples scored for Figs. 2c and 3c are described in Methods. Each analysis used the SNPs a model scored unless a shared set is stated.

**Table S5. Chromatin accessibility data.** Open chromatin was defined per context as a SNP inside a peak in both replicates (rice and *Arabidopsis*; HOMER peak calls as deposited) or inside a deposited accessible chromatin region (maize; the authors’ filtered ACRs). Files are each sample's GEO supplementary peak file, used without realignment or peak re-calling; peaks, the number on the nuclear chromosomes (replicate 1 / replicate 2). Coordinates were used as deposited (rice IRGSP-1.0, *Arabidopsis* TAIR10, maize B73 v4).

| Species | Tissue or preparation | GEO series | Samples | Peaks | Source |
| --- | --- | --- | --- | --- | --- |
| Rice | root tip | GSE101482 | GSM2704263, GSM2704264 | 26,293 / 53,871 | (70) |
| *Arabidopsis* | root tip, INTACT-purified nuclei | GSE101482 | GSM2704255, GSM2704256 | 23,288 / 23,690 | (70) |
| *Arabidopsis* | root tip, crude nuclei | GSE101482 | GSM2704257, GSM2704258 | 11,702 / 15,813 | (70) |
| *Arabidopsis* | root hair cells | GSE101482 | GSM2704267, GSM2704268 | 52,373 / 35,679 | (70) |
| *Arabidopsis* | non-hair epidermal cells | GSE101482 | GSM2704265, GSM2704266 | 52,278 / 31,212 | (70) |
| Maize | leaf | GSE120304 | GSM3398046 | 32,111 | (71) |
| Maize | ear | GSE120304 | GSM3398047 | 27,075 | (71) |